\documentclass[reprint,amsmath,amssymb,aps,prd]{revtex4-2}

\usepackage[utf8]{inputenc}
\usepackage{hyperref}
\usepackage{microtype}
\usepackage{scalerel}
\usepackage{tikz}
\usetikzlibrary{svg.path}
\usepackage[normalem]{ulem}
\usepackage{graphicx}
\usepackage{xcolor}
\usepackage{float}
\usepackage{comment}

\newif\ifnotes\notestrue

\definecolor{orcidlogocol}{HTML}{A6CE39}
\tikzset{
  orcidlogo/.pic={
    \fill[orcidlogocol] svg{M256,128c0,70.7-57.3,128-128,128C57.3,256,0,198.7,0,128C0,57.3,57.3,0,128,0C198.7,0,256,57.3,256,128z};
    \fill[white] svg{M86.3,186.2H70.9V79.1h15.4v48.4V186.2z}
                 svg{M108.9,79.1h41.6c39.6,0,57,28.3,57,53.6c0,27.5-21.5,53.6-56.8,53.6h-41.8V79.1z M124.3,172.4h24.5c34.9,0,42.9-26.5,42.9-39.7c0-21.5-13.7-39.7-43.7-39.7h-23.7V172.4z}
                 svg{M88.7,56.8c0,5.5-4.5,10.1-10.1,10.1c-5.6,0-10.1-4.6-10.1-10.1c0-5.6,4.5-10.1,10.1-10.1C84.2,46.7,88.7,51.3,88.7,56.8z};
  }
}

\newcommand\orcidicon[1]{\href{https://orcid.org/#1}{\mbox{\scalerel*{
\begin{tikzpicture}[yscale=-1,transform shape]
\pic{orcidlogo};
\end{tikzpicture}
}{|}}}}

\begin{document}

\title{Model-independent reconstruction of the dark-sector interaction \\ and its thermodynamic interpretation}

\author{Isaac González-Daniel$^1$}
\email{isaac.gonzalezda@alumno.buap.mx}

\author{Gilberto Aguilar-Pérez$^{2}$\orcidicon{0000-0001-6821-4564}}
\email{gilaguilar@uv.mx}

\author{Ana A. Avilez-L\'opez$^{1,3}$\orcidicon{0000-0003-2223-4716}}
\email{aavilez@fcfm.buap.mx}

\author{Miguel Cruz$^2$\orcidicon{0000-0003-3826-1321}}
\email{miguelcruz02@uv.mx}

\affiliation{$^1$Facultad de Ciencias F\'{\i}sico Matem\'aticas, Benem\'erita Universidad Aut\'onoma de Puebla, Apdo. Postal 1152, Puebla, Pue., M\'exico,\\
$^2$Facultad de F\'{\i}sica, Universidad Veracruzana 91097, Xalapa, Veracruz, M\'exico,\\
$^3$Centro Internacional de F\'isica Fundamental, Benem\'erita Universidad Aut\'onoma de Puebla, Apdo. Postal 1152, Puebla, Pue., M\'exico.}

\begin{abstract}
Using Gaussian processes, we reconstruct the interaction term $Q(z)$ between dark matter and dark energy directly from the background expansion history, without assuming any functional form for the coupling. Inverting the Friedmann and Raychaudhuri equations for a two-fluid dark sector, we obtain a closed algebraic expression for $Q$ in terms of $H(z)$, $H'(z)$, $H''(z)$, and the dark energy equation of state $\omega_{d}(z)$; equivalently, in terms of the cosmographic parameters, $Q$ is fixed by the jerk and the deceleration parameters alone. We supply a thermodynamic description of the reconstruction: the specific heats $C_{V}$ and $C_{p}$ of the dark sector are written in closed form in terms of $Q$, and we show that the interaction and the specific heat at constant pressure of the universe are one and the same observable, $C_{p}=-VQ/[T'(1+z)H]$, so that $Q=0$, $C_{p}=0$ and $j=1$ are equivalent statements. The positivity of $C_{p}-C_{V}$ then becomes the purely kinematic stability criterion $2j-6q+1>0$, and the heat capacities themselves can be reconstructed, either in a temperature-independent reduced form or assuming that the cosmic fluid shares the temperature of the apparent horizon. We apply the method to five type Ia supernova compilations (Union2.1, DES-SN5YR, Pantheon+, Union3 and DES-Dovekie) and to cosmic chronometers combined with DESI DR2 BAO, marginalizing over the hyperparameters of the GP, whose marginal likelihood is remarkably flat and whose uncertainty dominates that of $j$. The present jerk parameter is consistent with unity for all data sets (e.g. $j_{0}=0.91^{+0.22}_{-0.14}$ for DES-Dovekie and $0.80^{+0.24}_{-0.12}$ for Union3), so that $Q_{0}$ is compatible with zero, while $2j_{0}-6q_{0}+1\simeq6$ and $C_{p}>C_{V}$ holds at $95\%$ confidence from $z=0$ up to $z\simeq0.5$--$1.5$, depending on the data set. Within the redshift range where each reconstruction is controlled by the data, the medians of $Q$ change sign, but $Q=0$ remains within the $95\%$ bands for every data set except DES-SN5YR, and this departure is not confirmed by its recalibrated version, DES-Dovekie, nor by the other data sets. Through the dark degeneracy, the $w$CDM fit to DESI DR2 BAO and Pantheon+ ($w=-0.92\pm0.04$) corresponds to a vacuum energy decaying into dark matter with $Q_{0}/H_{0}^{3}=0.50^{+0.21}_{-0.24}$, within the non-parametric bounds. We relate our results to previous work and highlight the key differences.
\end{abstract}

\maketitle
\section{Introduction}\label{sec:intro}

Two decades after the discovery of the late-time accelerated expansion of the
Universe \cite{Riess1998,Perlmutter1999}, the physical nature of the component driving it remains unknown. The concordance model, $\Lambda$CDM, describes the cosmological observations with remarkable success. However, it rests on two dark components whose only established coupling is gravitational, and it carries well-known theoretical difficulties: the discrepancy between the observed value of the cosmological constant and the vacuum energy expected from quantum field theory \cite{Weinberg1989}, and the coincidence problem, i.e., the fact that the dark matter and dark energy densities are of the same order precisely at the present epoch \cite{Zlatev1999}. On the observational side, the persistent tension between the local determination of $H_{0}$ and the value
inferred from the cosmic microwave background \cite{Riess2022,DiValentino2021,DiValentinobook}, together with the $S_{8}$ discrepancy, has kept the question of extensions to $\Lambda$CDM open \cite{Abdalla2022}. Recent results from DESI, which favor an evolving dark energy equation of state when combined with supernova and CMB data \cite{DESI2025}, have added considerable weight to this discussion.

A natural generalization is to drop the requirement that the energy densities of dark matter and dark energy are each conserved independently. General relativity only enforces the conservation of the \emph{total} energy-momentum tensor through the Bianchi identities; splitting the dark sector into two independently conserved fluids is an additional hypothesis with no fundamental justification \cite{Amendola2000,WangReview2016,WangReview2024,Bolotin2015}. Once this hypothesis is dropped, an interaction term $Q$ appears in the continuity equations, transferring energy between the dark components. Interacting dark energy (IDE) models have been shown to alleviate the coincidence problem and, in several realizations, to relieve the $H_{0}$ tension \cite{Aguilar2022,van_der_Westhuizen_2025,van_der_Westhuizen_20252,intH01,intH02,intH03,ZimdahlPavon2001,Chimento2003,delCampo2009,Yang2018tale,Pan2019dyn,vdW2025III}. The DESI BAO measurements have renewed this interest: several analyses have re-examined interacting scenarios in their light \cite{Giare2024,Silva2025,PanSaridakis2026,Figueruelo2026}, and some of them report a mild preference for a non-vanishing coupling, possibly changing sign with redshift \cite{Guedezounme2026,LiZhang2025,intH03,Yang2026beyond}, although the Bayesian evidence generally still favors $\Lambda$CDM \cite{Yang2026beyond}, and it has been stressed that apparent detections of a coupling can be produced by the analysis choices themselves \cite{DiValentinoMena2020}.

The main challenge for the IDE program is that no existing theory provides a prediction for $Q$. The literature has therefore proceeded largely by \emph{postulating} functional forms, most commonly $Q\propto H\rho_{m}$, $Q\propto H\rho_{d}$ or linear combinations, occasionally with a sign that switches during the evolution \cite{chap,Bolotin2015,Pan2019sign}. Such choices are convenient, but they inevitably bias the inference: as emphasized in \cite{Escamilla2023}, fixing a specific parametrization predetermines whether the coupling may switch sign, exhibit oscillatory behavior, or become zero. This has led to an expanding literature on model-independent, non-parametric methods such as Gaussian processes, artificial neural networks, and various binning and interpolation techniques used to study the dark sector; see, for instance, references \cite{Seikel2012,Bonilla2021,Cai2010,Salvatelli2014,Escamilla2023,SenPavon2008,Solano2012,YangGuoCai2015,Wang2015,CaiTamaniniYang2017,Yang2019rec,Mukherjee2021,vonMarttens2021,Bonilla2022,LiZhang2025}.

In this paper, we take a route that differs in an essential way from the reconstructions performed so far. Rather than proposing a parametrized functional form of $Q$ and constraining its parameters against observational data, we use the Gaussian process technique to construct a distribution for background cosmological observables as random variables at each redshift and \emph{invert} the background field equations to determine the corresponding distribution for the interaction term along the redshift domain. The data considered here  
are type Ia supernova (SN Ia) distance moduli from five compilations: the Union2.1 compilation of the Supernova Cosmology Project \cite{Suzuki2012} and the five-year sample of the Dark Energy Survey (DES-SN5YR) \cite{DESSN}, together with three more recent and precise samples, namely Pantheon+ \cite{Scolnic2022,Brout2022}, Union3 \cite{Rubin2025}, and the DES-SN5YR sample recalibrated with the Dovekie photometric calibration (DES-Dovekie) \cite{Popovic2026}. As an independent route to the expansion history we also use direct determinations of $H(z)$ from cosmic chronometers (CC) \cite{Simon2005,Stern2010,Moresco2012,Moresco2015,Moresco2016,Moresco2020,Moresco2022} combined with the radial BAO distances of DESI DR2 \cite{DESI2025}. For a spatially flat Friedmann-Lema\^{\i}tre-Robertson-Walker (FLRW) universe filled with pressureless matter and a dark energy component with equation of state $\omega_{d}(z)$, the Friedmann and Raychaudhuri equations determine $\rho_{m}$ and $\rho_{d}$ algebraically in terms of $H$ and $H'$; substituting into the continuity equation then yields $Q$ as an explicit functional of $H$, $H'$ and $H''$. The interaction term thus ceases to be a fitted function and becomes a derived random variable with a distribution (reconstruction) compatible with observations: any reconstruction of the expansion history and its first two derivatives immediately produces a reconstruction of $Q$. This is precisely the type of information that Gaussian process regression provides, since the derivatives of a Gaussian process are themselves Gaussian processes with analytically known covariances \cite{Seikel2012,Rasmussen2006}. 

The second ingredient of this work is thermodynamic. In the IDE literature, the sign and magnitude of $Q$ are usually restricted by phenomenological requirements, such as avoiding negative energy densities, preserving structure formation, and keeping the effective dark matter equation of state close to zero. Thermodynamics provides a physically sharper set of conditions. Treating the dark sector as a fluid endowed with a temperature and entropy, the second law relates the direction of the energy flow to the relative temperatures of the components \cite{Cardenas2019,Lepe2016}, while
the specific heats $C_{V}$ and $C_{p}$, and in particular the positivity of their difference, encode thermodynamic stability. Here we make contact with the cosmographic construction of the specific heats of the universe due to Luongo and Quevedo \cite{Luongo2014}, who showed that $C_{p}$ is controlled by $j-1$ and $C_{V}$ by $2q-1$. Since our reconstruction gives $Q\propto1-j$, the two results turn out to describe the same quantity from opposite ends: what is a response function of the cosmic fluid in the one-fluid picture is the rate of dark-sector energy exchange in the two-fluid
picture. We derive closed expressions for these quantities in terms of the
reconstructed $Q$ and use them throughout the paper to interpret the results.

It is useful to state explicitly what is new here with respect to previous non-parametric reconstructions of the coupling \cite{Cai2010,Salvatelli2014,Solano2012,YangGuoCai2015,Wang2015,Mukherjee2021,vonMarttens2021,Bonilla2022,Escamilla2023,LiZhang2025}. (i) The interaction is not parametrized, binned, or integrated forward: the field equations are inverted algebraically, so that $Q$ is an explicit functional of $H$, $H'$, $H''$ and of the intrinsic equation of state, and, for constant $\omega_{d}$, a function of the deceleration and jerk parameters only. (ii) This cosmographic form identifies the coupling with the specific heat at constant pressure of the cosmic fluid, and turns thermodynamic stability, $C_{p}>C_{V}$, into the kinematic inequality $2j-6q+1>0$, which can be tested directly on the data without specifying a temperature law. (iii) We show how the thermodynamic variables themselves can be reconstructed, either in a temperature-independent reduced form or under the assumption that the cosmic fluid shares the temperature of the apparent horizon. (iv) We propagate the uncertainty of the GP hyperparameters, which turns out to dominate the error budget of the jerk parameter: their marginal likelihood is very flat, and fixing them at its maximum, as is customary, underestimates the uncertainty of $j(z)$, and hence of $Q(z)$, so that features of a few nominal standard deviations obtained in that way must be interpreted with caution.

The paper is organized as follows. Section~\ref{sec:model} sets up the interacting two-fluid cosmology and derives the reconstruction formulae for $Q$, both for a dynamical and for a constant dark energy equation of state, together with their cosmographic form. Section \ref{sec:thermo} develops the thermodynamics of the interacting dark sector, establishes the identification of the coupling with the specific heat at constant pressure, and provides an interpretation of the results, including the thermodynamic variables that can be reconstructed directly from the data (Sec.~\ref{sec:thermo_rec}). Section \ref{sec:gp} describes the Gaussian process methodology and the supernova, cosmic chronometer and BAO data employed. Section \ref{sec:results} presents the reconstructed cosmographic
parameters and the interaction term, discussed in the light of Sec. \ref{sec:thermo}.
Section \ref{sec:comparison} compares our approach and findings with previous model-independent reconstructions of the interaction kernel, in particular with Ref. \cite{Escamilla2023}. We conclude in Sec. \ref{sec:conclusions}. Appendix \ref{app:derivation} presents the explicit derivation of the reconstruction formula, while Appendix \ref{app:omega} aims to clarify the origin of the equation of state used in the reconstruction. Throughout this work we use units in which $8\pi G=1$, so that $\rho_{i}=8\pi G\hat\rho_{i}$ with $\hat\rho_{i}$ expressed in physical units.

\section{Interacting two-fluid cosmology}
\label{sec:model}

We consider a spatially flat FLRW universe filled with two interacting components: pressureless matter $\rho_{m}$ and a dark energy component $\rho_{d}$
characterized by a possibly redshift(time)-dependent equation of state $p_{d}=\omega_{d}(z)\rho_{d}$. The background dynamics is governed by the Friedmann equations
\begin{align}
 3H^{2} &= \rho_{m}+\rho_{d}, \label{eq:friedmann1}\\
 \dot H &= -\tfrac12\left[\rho_{m}+(1+\omega_{d})\rho_{d}\right],
\label{eq:friedmann2}
\end{align}
together with the total energy conservation law, which we split into two interacting continuity equations,
\begin{align}
\dot\rho_{m}+3H\rho_{m} &= Q, \label{eq:cont_m}\\
\dot\rho_{d}+3H(1+\omega_{d})\rho_{d} &= -Q. \label{eq:cont_d}
\end{align}
Here $Q$ denotes the interaction term. With this convention, $Q>0$ corresponds to an energy transfer from dark energy to matter, and $Q<0$ to the opposite flow; $Q=0$ recovers the minimally coupled case, and $Q=0$ together with $\omega_{d}=-1$ recovers $\Lambda$CDM.

To make a distinction, it is useful at this stage to introduce a second equation of state, which is typically the one encountered in the literature. Equation \eqref{eq:cont_d} can always be recast as a standard continuity equation,
\begin{equation}
\dot\rho_{d}+3H\big[1+\omega_{D}(z)\big]\rho_{d}=0,
\label{eq:wD_def}
\end{equation}
provided one defines
\begin{equation}
\omega_{D}(z)\equiv\omega_{d}(z)+\frac{Q(z)}{3H(z)\rho_{d}(z)} .
\label{eq:wD_defb}
\end{equation}
We shall consistently reserve $\omega_{d}$ for the \emph{intrinsic} equation of state appearing in
$p_{d}=\omega_{d}\rho_{d}$, i.e., the genuine ratio of pressure to energy density of the dark energy fluid, and $\omega_{D}$ for the \emph{effective} equation of state; in other words, the one that an observer who assumes the two dark components to be separately conserved would infer from the expansion history. The two coincide, $\omega_{D}=\omega_{d}$, if and only if $Q=0$: the entire difference between them
is the interaction. Additionally, the case $\omega_{d}=\mbox{const.}$ does not imply $Q=0$. This distinction is what makes the thermodynamic analysis below well posed, since
the pressure of the dark sector is $p=\omega_{d}\rho_{d}$ while its \emph{evolution} is governed by
$\omega_{D}$. Using the well-known relation between cosmic time and redshift, $d/dt=-H(1+z)d/dz$, Eqs.~\eqref{eq:cont_m} and \eqref{eq:cont_d} can be formally integrated, yielding
\begin{align}
\rho_{m}(z) &= \rho_{m,0}(1+z)^{3}-(1+z)^{3}\!\int_{0}^{z}\!\!dz'\,
\frac{Q(z')}{H(z')(1+z')^{4}}, \label{eq:rho_m_int}\\
\rho_{d}(z) &= \rho_{d,0}(1+z)^{3[1+\omega_{d}]}\nonumber\\
&\quad+(1+z)^{3[1+\omega_{d}]}\!\int_{0}^{z}\!\!dz'\,
\frac{Q(z')}{H(z')(1+z')^{4+3\omega_{d}}}.
\label{eq:rho_d_int}
\end{align}
The second expression holds for constant $\omega_{d}$; for a varying $\omega_{d}$ the factor $(1+z)^{3(1+\omega_{d})}$ is replaced by $\exp[3\int_{0}^{z}(1+\omega_{d})\,dz'/(1+z')]$, both outside and (inverted) inside the integral. Both densities thus depart from their usual scaling behaviors due to contributions that are determined solely by $Q$. Substituting into Eq. \eqref{eq:friedmann1} gives an integral representation of the Hubble parameter, which makes explicit that the whole effect of the interaction at the background level is a deformation of the expansion history.

\subsection{Reconstruction of the interaction term}
\label{sec:reconstruction}

The representation given in Eqs. \eqref{eq:rho_m_int} and \eqref{eq:rho_d_int} is the one usually adopted when a form for $Q$ is assumed and the expansion history is computed forward. Here we proceed in the opposite direction. The second Friedmann equation \eqref{eq:friedmann2} can be written in terms of the redshift, yielding 
\begin{equation}
\rho_{m}+(1+\omega_{d})\rho_{d}=2(1+z)H\frac{dH}{dz},
\label{eq:friedmann2_z}
\end{equation}
and solving the linear system formed by Eqs. \eqref{eq:friedmann1} and \eqref{eq:friedmann2_z}, the
two energy densities are determined \emph{algebraically} by the expansion rate,
\begin{align}
\rho_{d}(z) &= \frac{2(1+z)HH'-3H^{2}}{\omega_{d}(z)}, \label{eq:rho_d_H}\\
\rho_{m}(z) &= \frac{3[1+\omega_{d}(z)]H^{2}-2(1+z)HH'}{\omega_{d}(z)}, \label{eq:rho_m_H}
\end{align}
where a prime denotes differentiation with respect to redshift. No integration and no initial condition on the densities are required: $H(z)$ and $\omega_{d}(z)$ fix them completely.
From the matter continuity equation \eqref{eq:cont_m} written as function of redshift, we obtain the following relation
\begin{equation}
\frac{Q(z)}{H(z)}=3\rho_{m}-(1+z)\frac{d\rho_{m}}{dz},
\label{eq:Q_general}
\end{equation}
so that inserting Eq. \eqref{eq:rho_m_H} into Eq. \eqref{eq:Q_general} delivers the interaction term entirely in terms of the background expansion history and its derivatives.

\subsection{General case: dynamical equation of state}
\label{sec:general_w}
Before reconstructing $Q$, it is helpful to recall some standard results that clarify the interpretation that must be adopted on what follows, (see Appendix \ref{app:omega}). An observer who takes the two dark-sector components to be minimally coupled (so that pressureless matter evolves as $\rho_{m,0}(1+z)^3$ for a specified $\Omega_{dm,0}$) can then deduce the dark energy equation of state directly from the expansion rate and its first derivative:
\begin{equation}
    \omega_{D}^{\rm rec}(z) =\frac{1}{3} \left(\frac{(1+z)(H^{2}(z))' - 3H^2(z)}{H^2(z) - \Omega_{dm,0}H_0^2(1+z)^3}\right).\label{var2}
\end{equation}
This is the well-known reconstruction of $\omega(z)$ from the background expansion under the assumption of separately conserved fluids \cite{Bonvin2006,Kunz2009}. Three equations of state must be kept distinct here:
\begin{itemize}
\item the intrinsic $\omega_{d}$, defined by $p_{d}=\omega_{d}\rho_{d}$, the genuine pressure to density ratio of the dark energy fluid; it is an input of the model, not a reconstructed quantity;
\item the effective $\omega_{D}$ of Eq. \eqref{eq:wD_defb}, which keeps $\rho_{d}$ as the dark energy density and hides the coupling in an effective pressure, $\omega_{D}=\omega_{d}+Q/(3H\rho_{d})$;
\item the reconstructed $\omega_{D}^{\rm rec}$ of Eq. \eqref{var2}, which instead reassigns the non-standard part of the matter density (see Eq. \eqref{eq:rho_m_int}), $\delta\rho_{m}\equiv\rho_{m}-\rho_{m,0}(1+z)^3$, to the dark sector, so that
\end{itemize}
\begin{equation}
\omega_{D}^{\rm rec}(z)=\frac{\omega_{d}\,\rho_{d}(z)}{\rho_{d}(z)+\delta\rho_{m}(z)} .
\label{eq:wDrec_split}
\end{equation}
Hence $\omega_{D}^{\rm rec}$ needs only $H$ and $H'$ (plus the assumed $\Omega_{dm,0}$), while $Q$ and $\omega_{D}$ need $H''$; the three coincide if and only if $Q=0$. Read in the interacting context, Eq. \eqref{var2} is precisely the statement of the dark degeneracy \cite{Kunz2009,vonMarttens2019}: a constant intrinsic $\omega_{d}$ coupled through $Q$ is indistinguishable, at the background level, from a minimally coupled dark energy with a dynamical $\omega_{D}^{\rm rec}(z)$. A practical consequence must be stressed: if the reconstructed $\omega_{D}^{\rm rec}(z)$ of Eq.~\eqref{var2} is inserted as the intrinsic $\omega_{d}(z)$ in the reconstruction formula \eqref{eq:Q_general_wz} below, the interaction vanishes identically, $Q\equiv0$, for any $H(z)$, because Eq.~\eqref{eq:rho_m_H} then returns $\rho_{m}=\rho_{m,0}(1+z)^{3}$ by construction (see Appendix~\ref{app:omega}). A dynamical intrinsic equation of state therefore cannot be borrowed from the background reconstruction itself; it has to be specified independently, and in Sec.~\ref{sec:results} we consider a family of constant values of $\omega_{d}$ and a CPL parametrization. We first consider the general situation $\omega_{d}=\omega_{d}(z)$. Carrying out the differentiation in Eq. \eqref{eq:Q_general} (see Appendix~\ref{app:derivation}) one finds
\begin{align}
Q(z) &= -\frac{H(z)}{\omega_{d}^{2}}\Big[\,
2(1+z)^{2}HH'\omega_{d}' -9\omega_{d}(\omega_{d}+1)H^{2} \nonumber \\
& - 2(1+z)^{2}\omega_{d}(HH''+H'^{2}) -3(1+z)H^{2}\omega_{d}'\nonumber \\
& + 2(1+z)HH'\omega_{d}(3\omega_{d}+5)\Big],
\label{eq:Q_general_wz}
\end{align}
where $\omega_{d}'\equiv d\omega_{d}/dz$. The terms proportional to $\omega_{d}'$ (which involve only $H$ and $H'$) encode the effect of a varying dark energy equation of state and vanish identically in the constant $\omega_{d}$ limit.

\subsection{Constant equation of state}
\label{sec:const_w}
For the phenomenologically relevant case $\omega_{d}=\mathrm{const}$ the reconstruction simplifies considerably,
\begin{align}
Q(z) = -\frac{H(z)}{\omega_{d}}\Big[
&-2(1+z)^{2}\big(HH''+H'^{2}\big)\nonumber\\
&+2(1+z)HH'(3\omega_{d}+5)
-9(\omega_{d}+1)H^{2}
\Big].
\label{eq:Q_final}
\end{align}
A remark on consistency is in order. Given $H(z)$, the Friedmann and Raychaudhuri constraints \eqref{eq:friedmann1} and \eqref{eq:friedmann2_z} fix $\rho_m$ and $\rho_d$ algebraically up to the single free function $\omega_{d}(z)$, while the continuity equation \eqref{eq:Q_general} merely defines $Q$. A constraint relating $H$ and its derivatives would arise only if one additionally set $Q=0$: Eq. \eqref{eq:cont_d} would then reduce to $\rho_{d}=\rho_{d,0}(1+z)^{3(1+\omega_{d})}$ and, together with Eq. \eqref{eq:rho_d_H}, force $H(z)$ into the $w$CDM form. Here $Q$ is instead left free and precisely absorbs any deformation of the expansion history, so that a constant intrinsic $\omega_{d}$ is compatible with an arbitrary reconstructed $H(z)$. Consistently, $\omega_{d}$ is never inferred from the data: the reconstruction determines $Q(z)$---equivalently the effective equation of state---while $\omega_{d}$ is fixed as a label for the dark-energy pressure entering the thermodynamics of Sec.~\ref{sec:thermo}.
Two features deserve comment. First, although the intermediate expressions
\eqref{eq:rho_d_H} and \eqref{eq:rho_m_H} contain explicit factors $1/\omega_{d}$, the reconstruction is perfectly regular at $\omega_{d}=-1$; the cosmological constant-like case is therefore accessible without any limiting procedure. Second, in that limit $Q=0$ implies a strictly constant dark energy density and reduces the model to $\Lambda$CDM, whereas a nonvanishing $Q(z)$ induces an effective dynamical behavior of the vacuum energy while preserving the structure of the Friedmann equations at the background level, which corresponds to a degeneracy between dynamical dark energy and interacting scenarios, as stated in \cite{vonMarttens2019}.

\subsection{Cosmographic representation}
\label{sec:cosmography}

The reconstruction takes on a particularly transparent form when expressed in terms of the cosmographic parameters defined from the Taylor expansion of the scale factor \cite{Visser2004}
\begin{equation}
q\equiv-1-\frac{\dot H}{H^{2}},\qquad
j\equiv\frac{\ddot H}{H^{3}}-3q-2 .
\end{equation}
A direct computation (Appendix \ref{app:derivation}) shows that Eq. \eqref{eq:Q_final} is equivalent to
\begin{equation}
Q(z)=\frac{H^{3}(z)}{\omega_{d}}\Big[2j(z)-6q(z)(1+\omega_{d})+(1+3\omega_{d})\Big],
\label{eq:Q_cosmography}
\end{equation}
this is a remarkable statement: at the background level, the interaction between the dark
components is fixed by the jerk and deceleration parameters alone. For $\omega_{d}=-1$, Eq. \eqref{eq:Q_cosmography} reduces to
\begin{equation}
Q(z)=2H^{3}(z)\big[1-j(z)\big],
\label{eq:Q_jerk}
\end{equation}
so that any measured departure of the jerk from unity translates directly into a non-vanishing dark sector coupling, with $j<1$ corresponding to $Q>0$. The jerk parameter is thus promoted from serving merely as a general consistency test of $\Lambda$CDM to acting as a direct observable of the interaction, because $j=1$ leads to $Q=0$, which reproduces the standard $\Lambda$CDM case. Evaluating Eq. \eqref{eq:Q_cosmography} at present time ($z=0$) gives
\begin{equation}
Q_{0}=\frac{H_{0}^{3}}{\omega_{d}}\Big[2j_{0}-6q_{0}(1+\omega_{d})+(1+3\omega_{d})\Big],
\end{equation}
where the zero subscript implies the evaluation of any cosmological quantity at $z=0$. If we demand $Q_{0}>0$, which, as discussed in Sec.~\ref{sec:thermo}, is the thermodynamically
preferred direction of energy flow, then for an accelerating universe ($q_{0}<0$) and
$-1\le\omega_{d}<-1/3$, we obtain the bound
\begin{equation}
j_{0}<-3|q_{0}|(1+\omega_{d})+\tfrac12\big|1+3\omega_{d}\big|,
\label{eq:jerk_bound}
\end{equation}
which for $\omega_{d}=-1$ reduces to $j_{0}<1$. The non-interacting case is recovered consistently with $j_{0}=1$ and $\omega_{d}=-1$. Therefore, within this framework, a measurement of $j_{0}$ significantly below unity indicates a positive dark sector coupling due to Eq. \eqref{eq:jerk_bound}.

\section{Thermodynamics of the interacting dark sector}
\label{sec:thermo}

Before turning to the data, we establish what thermodynamics leads us to expect for $Q$. Since no fundamental theory dictates the coupling, thermodynamic consistency is one of the few first-principles available, and it will be used repeatedly in Secs. \ref{sec:results} and \ref{sec:comparison} to interpret the reconstruction.

\subsection{The second law and the direction of the energy flow}
\label{sec:second_law}

Treating each dark component as a fluid with its own temperature $T_{i}$ and entropy $S_{i}$, the Gibbs relation applied to the comoving volume gives, for the interacting system, entropy production proportional to $Q(1/T_{m}-1/T_{d})$. The second law then ties the sign of $Q$ to the temperature hierarchy of the dark
sector \cite{Cardenas2019,Lepe2016,PavonWang2009,WangPavon2008,Jamil2010}: a transfer of energy from dark energy to dark matter, $Q>0$, is compatible with a non-decreasing total entropy provided
$T_{d}>T_{m}$, which is the configuration favored by explicit reconstructions of the dark
temperatures from data \cite{Cardenas2019}. Conversely, $Q<0$ requires $T_{m}>T_{d}$.

Three consequences will be relevant below. (i) The thermodynamically most straightforward case is a monotonically increasing $Q>0$ over the entire observational range, which is also preferred from a phenomenological perspective: it slows
down the dilution of matter, keeps the two densities comparable over the
evolution, and hence alleviates the coincidence problem, while preventing $\rho_{m}$ from turning negative at early times. (ii) A change of sign in $Q$ during the cosmic evolution is not forbidden, but it is a strong statement: it inevitably forces the two temperatures to intersect and thus indicates a qualitative change in the thermal state of the dark sector rather than just a quantitative modification \cite{Lepe2016}. (iii) Because the entropy production is weighted by $1/T_{m}-1/T_{d}$, the second law constrains the sign of $Q$ far more tightly than its amplitude; thermodynamics tells us where the energy flows, while the data must tell us how much. 
{It is worth mentioning that among the possible scenarios involving interactions in the dark sector, a physically well-motivated case with $Q<0$ arises in models of unstable dark matter decaying into dark radiation \cite{Juarez2025}. However, assessing the thermodynamic consistency of scenarios considering interactions between dark matter and dark radiation within the framework adopted in this work remains an open question.} 

\subsection{Specific heats of the dark sector}
\label{sec:specific_heats}

A more quantitative perspective is offered by the response functions. Beginning with the standard definitions \cite{callen}
\begin{equation}
C_{V}=\frac{\partial U}{\partial T}=\frac{1}{T'}\frac{dU}{dz},\qquad
C_{p}=\frac{\partial h}{\partial T}=\frac{1}{T'}\frac{dh}{dz},
\end{equation}
with $U=\rho V$ the internal energy and $h=(\rho+p)V$ the enthalpy of the dark sector. Here
$\rho=\rho_{m}+\rho_{d}$ and $p=p_{d}=\omega_{d}\rho_{d}$ are the total energy density and the total pressure of the interacting dark sector; note that it is the \emph{intrinsic} parameter $\omega_{d}$ that appears here, since the pressure of the dark sector is a genuine physical quantity and matter is pressureless, whereas the effective parameter $\omega_{D}$ of Eq. \eqref{eq:wD_def} governs the
\emph{evolution} of $\rho_{d}$. $T$ is the temperature of the fluid and $T'$ its derivative with respect to redshift. Taking $U=V_{0}\rho(1+z)^{-3}$,
\begin{equation}
\frac{dU}{dz}=V_{0}(1+z)^{-3}\left[\frac{d\rho}{dz}-\frac{3\rho}{1+z}\right],
\end{equation}
and using the fact that the \emph{total} energy density of the dark sector obeys the continuity equation $\dot\rho+3H(\rho+p)=0$, then $d\rho/dz=3(\rho+p)/(1+z)$, we obtain
\begin{equation}
C_{V}=\frac{1}{T'}\frac{3V_{0}\,p}{(1+z)^{4}}
=\frac{1}{T'}\frac{3V_{0}}{(1+z)^{4}}\,\omega_{d}\rho_{d}.
\label{eq:CV}
\end{equation}
Through Eq.~\eqref{eq:rho_d_int}, $\rho_{d}$ carries an explicit dependence on the interaction: the
specific heat at constant volume responds to $Q$ in an \emph{integrated} way, through the whole cosmic history encoded in the integral over $Q/H$. 

For the specific heat at constant pressure, a short computation gives
\begin{equation}
C_{p}=C_{V}+\frac{V(z)}{T'}\left[\frac{dp}{dz}-\frac{3p}{1+z}\right]
=\frac{V(z)}{T'}\frac{dp}{dz},
\end{equation}
where Eq. \eqref{eq:cont_d} written in terms of the redshift is
$\rho_{d}'=3(1+\omega_{d})\rho_{d}/(1+z)+Q/[(1+z)H]$, so that
\begin{align}
C_{p}&=\frac{V(z)}{T'}\left[\omega_{d}'\rho_{d}+\omega_{d}\rho_{d}'\right]\nonumber\\
&=\frac{V(z)}{T'}\left[\left\{\omega_{d}'+\frac{3\omega_{d}(1+\omega_{d})}{1+z}\right\}\rho_{d}
+\frac{\omega_{d}\,Q(z)}{(1+z)H(z)}\right].
\label{eq:Cp}
\end{align}
The contrast with $C_{V}$ is instructive. Unlike $C_{V}$, the specific heat at constant pressure reacts \emph{instantaneously} to the interaction rate through the algebraic term $Q(z)/H(z)$. The
pair $(C_{V},C_{p})$ therefore probes two different aspects of the coupling: its accumulated effect and its local rate. This is one of the reasons why an explicit reconstruction of $Q(z)$, as opposed to a constraint on the amplitude of an assumed kernel, is thermodynamically valuable.

It is worth spelling out the non-interacting limit, which serves as a consistency check. Setting $Q=0$ in Eq. \eqref{eq:wD_def} gives $\omega_{D}=\omega_{d}$: with no energy exchange, the effective and the intrinsic equations of state coincide, as commented before, and the dark energy density recovers its standard scaling $\rho_{d}(z)=\rho_{d,0}(1+z)^{3(1+\omega_{d})}$ for a constant $\omega_{d}$. If we specialize to $\omega_{d}=-1$, then $\rho_{d}=\rho_{d,0}$ and
Eqs.~\eqref{eq:CV}--\eqref{eq:Cp} give, for $T'>0$,
\begin{equation}
C_{V}=-\frac{V(z)}{T'}\frac{3\rho_{d,0}}{1+z}<0,
\qquad
C_{p}=0 ,
\end{equation}
where the vanishing of $C_{p}$ follows from the factor $(1+\omega_{d})$ in Eq.~\eqref{eq:Cp}. The negative $C_{V}$ is the familiar signature of a self-gravitating, accelerating configuration. Our formulation thus recovers the thermodynamics of $\Lambda$CDM in the appropriate limit.

\subsection{The interaction as a thermodynamic response function}
\label{sec:Q_as_Cp}

The expressions above acquire an interesting meaning when written cosmographically. Luongo
and Quevedo \cite{Luongo2014} constructed the specific heats of the universe, treating it as a \emph{single} perfect fluid, with total density $\rho_{t}$ and total pressure $P$, and expressed them in terms of the cosmographic parameters. Repeating their computation with $U=\rho_{t}V$,
$h=(\rho_{t}+P)V$ and $V=V_{0}(1+z)^{-3}$, and using the continuity equation for the total fluid, one finds
\begin{align}
C_{V}&=\frac{3V_{0}}{T'}\frac{H^{2}}{(1+z)^{4}}\big[2q(z)-1\big], \label{eq:CV_cosmo}\\
C_{p}&=\frac{2V_{0}}{T'}\frac{H^{2}}{(1+z)^{4}}\big[j(z)-1\big]. \label{eq:Cp_cosmo}
\end{align}
Comparing Eq.~\eqref{eq:Cp_cosmo} with the cosmographic form of the reconstructed interaction, Eq.~\eqref{eq:Q_jerk}, and with our two-fluid
expression \eqref{eq:Cp} evaluated at $\omega_{d}=-1$, all three agree identically and give
\begin{equation}
C_{p}(z)=-\,\frac{V(z)}{T'}\,\frac{Q(z)}{(1+z)H(z)}.
\label{eq:Cp_equals_Q}
\end{equation}
Equation~\eqref{eq:Cp_equals_Q} is, in our view, the most compact way of stating what the
reconstruction measures. \emph{The specific heat at constant pressure of the universe and the dark-sector interaction are the same observable}, related by a strictly positive kinematic factor and an overall sign. A vanishing coupling and a vanishing $C_{p}$ are the same statement, and both are equivalent to $j=1$; a positive energy transfer from dark energy to dark matter corresponds to $C_{p}<0$.

Two aspects of this correspondence deserve emphasis. First, it constitutes a nontrivial consistency check of Sec. \ref{sec:specific_heats}: Ref. \cite{Luongo2014} treats the cosmic fluid as a single component within the standard cosmology description, while we split the dark sector in two and let them exchange energy. Two different decompositions of the same background produce the same response function, as they must, since $C_{p}$ is defined in terms of the total enthalpy, it does not depend on the particular way the fluid is partitioned. What in the one-fluid framework is interpreted as a thermodynamic property of the universe is, in the two-fluid framework, understood as the rate of energy transfer between the dark components.

Second, it turns a thermodynamic quantity into something that has already been measured. Fitting the
third-order cosmographic expansion of the luminosity distance to the Union 2.1 compilation,
Ref.~\cite{Luongo2014} obtained $q_{0}=-0.628^{+0.085}_{-0.082}$ and $j_{0}=0.979^{+0.531}_{-0.563}$,
and hence $C_{p0}=-0.030^{+0.748}_{-0.793}$ and $C_{V0}=-1.587^{+0.156}_{-0.151}$, in units of
$10^{52}\,\mathrm{J\,K^{-1}}$ with $T'\equiv1\,\mathrm{K}$. Read through
Eq.~\eqref{eq:Cp_equals_Q}, their conclusion that ``$C_{p}$ is compatible with zero'' is precisely
the statement that the data are compatible with no dark-sector interaction, with a central value that
leans very slightly towards $Q_{0}>0$. Their $C_{V0}<0$, on the other hand, is by
Eq.~\eqref{eq:CV_cosmo} nothing but the statement $q_{0}<1/2$, i.e.\ that the universe is
accelerating; it carries no information about the coupling. We return to the comparison with our own
reconstruction in Sec.~\ref{sec:res_Q}.

\subsection{Thermodynamic Stability}
\label{sec:stability}

The difference of the specific heats,
\begin{equation}
C_{p}-C_{V}=\frac{V(z)}{T'}\left[\omega_{d}'\rho_{d}
+\frac{3\omega_{d}^{2}}{1+z}\rho_{d}
+\frac{\omega_{d}Q(z)}{(1+z)H(z)}\right],
\label{eq:Cp_minus_CV}
\end{equation}
is positive in the standard model limit given by $Q=0$, $\omega_{d}=-1$; it reduces to
$3V\rho_{d,0}/[T'(1+z)]>0$ and its positivity guarantees thermodynamic stability. Since
$Q$ enters Eq. \eqref{eq:Cp_minus_CV} linearly and is multiplied by $\omega_{d}<0$, the sign of the interaction plays a direct role in stability: a large positive $Q$ pushes $C_{p}-C_{V}$ towards negative values, so thermodynamic stability sets an \emph{upper bound} on the admissible amplitude of a positive coupling. 

The cosmographic representation of Sec.~\ref{sec:Q_as_Cp} makes this bound explicit and, more importantly, directly testable. Subtracting Eq.~\eqref{eq:CV_cosmo} from Eq. \eqref{eq:Cp_cosmo},
\begin{equation}
C_{p}-C_{V}=\frac{V_{0}}{T'}\frac{H^{2}(z)}{(1+z)^{4}}
\Big[2j(z)-6q(z)+1\Big],
\label{eq:stability_cosmo}
\end{equation}
so that, for $T'>0$, thermodynamic stability of the dark sector reduces to the purely kinematic inequality
\begin{equation}
2j(z)-6q(z)+1>0
\qquad\text{for all }z .
\label{eq:stability_criterion}
\end{equation}
This is a clean, model-independent criterion: it involves no equation of state, no assumption about the coupling, and no thermodynamic input beyond the sign of $T'$; it can be evaluated directly on any reconstruction of $q(z)$ and $j(z)$. For $\Lambda$CDM, $j=1$ and $q_{0}\simeq-0.55$ give $2j_{0}-6q_{0}+1\simeq6.3$, which is positive. Because the interaction enters through $j$ alone while the deceleration parameter is comparatively well determined, Eq. \eqref{eq:stability_criterion} translates into a lower bound on the jerk, $j>3q-1/2$, and hence, via Eq.~\eqref{eq:Q_jerk}, into an \emph{upper} bound on a positive coupling,
\begin{equation}
Q(z)<H^{3}(z)\big[3-6q(z)\big].
\label{eq:Q_stability_bound}
\vspace{3mm}
\end{equation}
Two remarks help to read this criterion on data. First, for $\Lambda$CDM ($j=1$) it reduces to $3-6q>0$, i.e. $q<1/2$. Since $q\to1/2$ during matter domination, $2j-6q+1\to0$ at high redshift even in the absence of interaction: pressureless matter has $C_{p}=C_{V}=0$, and the stability margin of the concordance model shrinks from $\simeq6$ today to $\simeq0.5$ at $z\simeq2.3$. A reconstruction can therefore establish $C_{p}-C_{V}>0$ with high significance only at low and intermediate redshift. Second, since $q$ and $j$ are reconstructed jointly from a single GP, the posterior distribution of $2j-6q+1$ follows directly from the samples, and the region where $C_{p}>C_{V}$ holds at a given confidence level is the set of redshifts at which the corresponding lower percentile of $2j-6q+1$ is positive (Sec.~\ref{sec:res_stability}).

\subsection{Thermodynamic variables accessible to the reconstruction}
\label{sec:thermo_rec}

The specific heats \eqref{eq:CV}--\eqref{eq:Cp} and \eqref{eq:CV_cosmo}--\eqref{eq:Cp_cosmo} carry the factor $1/T'$, so that their absolute values require a temperature law $T(z)$, which the background expansion alone cannot supply. There are two ways of turning them into reconstructible quantities. The first one is to move the unknown factor to the left-hand side and to work with the reduced heat capacities
\begin{align}
c_{V}&\equiv\frac{T'C_{V}}{V_{0}}=\frac{3H^{2}}{(1+z)^{4}}\big(2q-1\big),\nonumber\\
c_{p}&\equiv\frac{T'C_{p}}{V_{0}}=\frac{2H^{2}}{(1+z)^{4}}\big(j-1\big),\nonumber\\
c_{p}-c_{V}&=\frac{H^{2}}{(1+z)^{4}}\big(2j-6q+1\big),
\label{eq:reduced_c}
\end{align}
which depend only on $H$, $q$ and $j$ and therefore follow directly from the GP samples. Whenever $T'>0$, they have the same signs as $C_{V}$, $C_{p}$ and $C_{p}-C_{V}$, and they contain all the information on the coupling, since Eq.~\eqref{eq:Cp_equals_Q} gives simply $c_{p}=-Q/[H(1+z)^{4}]$.

The second way is to specify the temperature. A choice that introduces no new parameter is to assume that the cosmic fluid is in thermal equilibrium with the apparent horizon, whose temperature in a flat FLRW background is $T_{h}=H/2\pi$ \cite{GibbonsHawking1977,CaiKim2005}. Then $T_{h}'=H(1+q)/[2\pi(1+z)]$, so that $T_{h}'>0$ if and only if $q>-1$; the sign assumption $T'>0$ used throughout Sec.~\ref{sec:thermo} is thus equivalent, for this temperature, to a non-phantom effective expansion, a condition that can be checked on the data. Restoring $M_{p}^{2}=(8\pi G)^{-1}$, Eqs.~\eqref{eq:CV_cosmo}--\eqref{eq:Cp_cosmo} become
\begin{align}
C_{V}&=6\pi V_{0}M_{p}^{2}\,\frac{H\,(2q-1)}{(1+q)(1+z)^{3}},\nonumber\\
C_{p}&=4\pi V_{0}M_{p}^{2}\,\frac{H\,(j-1)}{(1+q)(1+z)^{3}},\nonumber\\
C_{p}-C_{V}&=2\pi V_{0}M_{p}^{2}\,\frac{H\,(2j-6q+1)}{(1+q)(1+z)^{3}},
\label{eq:C_horizon}
\end{align}
which are completely determined by the reconstruction up to the constant $V_{0}M_{p}^{2}H_{0}$. Other temperature laws, e.g. those following from the integrability condition of the Gibbs equation for a barotropic fluid \cite{Luongo2017}, can be treated in the same way; the reduced quantities \eqref{eq:reduced_c} are common to all of them.

\section{Gaussian process reconstruction of the expansion history}
\label{sec:gp}

The reconstruction formulae of Sec. \ref{sec:model} requires $H(z)$ together with $H'(z)$ and $H''(z)$. Obtaining second derivatives from data is notoriously delicate, and any parametric fit
would reintroduce exactly the bias we are trying to avoid. Gaussian processes (GP) are well suited to this task because the derivative of a GP is again a GP with analytically known covariance, so the uncertainty on $H'$ and $H''$ is propagated consistently rather than estimated by finite differences.

\subsection{Method}
\label{sec:gp_method}

A GP is a collection of random variables labeled with a parameter, any finite subset of which follows a joint Gaussian distribution. It allows the reconstruction of a function (and of its derivatives) directly from observations. Instead of assuming a functional parametric form, a posterior joint distribution is to be determined such that it is statistically consistent with data \cite{Seikel2012}. 

The function to be reconstructed is reinterpreted as a random variable at each value of $x$. Consistently with usual assumption that the observational data (at least the samples used in this work) correspond to Gaussian distributed random variables, the standard kernel proposal is that the reconstructed function is distributed in the same fashion.    
\begin{equation}
f(x)\sim\mathcal{GP}\big(\mu(x),K(x,\tilde x)\big),
\end{equation}
where $\mu(x)$ is the mean function and $K(x,\tilde x)$ is the covariance function usually dubbed as the kernel, which plays a key role in determining the correlations between the random variables $f(x)$ at different points and thereby controlling the smoothness and overall behavior of the reconstructed function. According to the previous considerations, we adopt the squared exponential kernel

\begin{equation}
k(x,\tilde x)=\sigma_{f}^{2}\,\exp\!\left(-\frac{(x-\tilde x)^{2}}{2\ell^{2}}\right),
\label{eq:kernel}
\end{equation}

which has the advantage of being infinitely differentiable, a necessary property here since we need at least two derivatives. The kernel hyperparameters $\sigma_f$ and $\ell$ control the vertical amplitude and the characteristic length scale, and hence the smoothness, of the reconstruction, respectively. These hyperparameters are typically inferred from the observational data (also dubbed as training data) by maximizing the following marginal likelihood.

\begin{widetext}
\begin{equation}
\ln p(y|X,\sigma_{f},\ell)=-\frac12(y-\mu)^{T}\big[K(X,X)+C\big]^{-1}(y-\mu)
-\frac12\ln\big|K(X,X)+C\big|-\frac{n}{2}\ln 2\pi ,
\label{eq:mgl}
\end{equation}
\end{widetext}

where $C$ is the observational data covariance matrix. Once the hyperparameters are fixed, the reconstruction is computed as a marginalized distribution. 

The derivatives of the reconstruction $f'(x),..,f^{(n)}(x)$ are Gaussian processes with covariance functions corresponding to the partial derivatives the covariance function of $f(x)$, that is

\begin{align}
f'(x)&\sim\mathcal{GP}\!\left(\mu'(x),
\frac{\partial^{2}k(x,\tilde x)}{\partial x\,\partial\tilde x}\right),\\
f''(x)&\sim\mathcal{GP}\!\left(\mu''(x),
\frac{\partial^{4}k(x,\tilde x)}{\partial x^{2}\,\partial\tilde x^{2}}\right),
\end{align}

together with the cross-covariances between the function and its derivatives.

Since inference (usually dubbed as ``the training'') of the hyperparameters in Eq. \eqref{eq:mgl} requires only the source data, it need not be repeated for each derivative. We implemented the GP regression of \texttt{GaPP} \cite{Seikel2012} in an independent code, using the closed form $\partial_{x}^{m}\partial_{\tilde x}^{n}k=\sigma_{f}^{2}(-1)^{m}\ell^{-(m+n)}\mathrm{He}_{m+n}(u)\,e^{-u^{2}/2}$, with $u=(x-\tilde x)/\ell$ and $\mathrm{He}_{n}$ the probabilists' Hermite polynomials, for all the derivative covariances up to third order. As in \texttt{GaPP}, the prior mean is set to zero. The full data covariance $C$ (statistical plus systematic) is used whenever it is available. The hyperparameters are obtained by maximizing Eq.~\eqref{eq:mgl} from a grid of starting points; we have checked that, for $\mu(z)$, our code reproduces the hyperparameters obtained with \texttt{GaPP} for the same data (Table~\ref{tab:hpm}). All derived quantities ($H$, $q$, $j$, $Q$, the specific heats) are non-linear functions of $(D',D'',D''')$, which are strongly correlated; we therefore draw $5\,000$ samples of the joint posterior of $(D,D',D'',D''')$ over a redshift grid, evaluate the derived quantities sample by sample, and quote the $68\%$ ($95\%$) bands as the $16$--$84$ ($2.3$--$97.7$) percentiles.

\subsection{Cosmographic parameters from the reconstruction of the SN Ia distance moduli}
\label{sec:cosmo_from_data}

The first model independent reconstruction was carried out using observations of the distance moduli and redshift of the SN Ia compilations described in Sec.~\ref{sec:data}. In order to compute the theoretical distance modulus at each redshift, it is convenient to define the normalized comoving distance
\begin{equation}
D(z)=\frac{H_{0}}{c}\frac{1}{1+z}\,10^{(\mu-25)/5},
\label{eq:D}
\end{equation}
in terms of which the cosmographic quantities and their uncertainties are derived from the derivatives of a single reconstructed function,
\begin{align}
H(z)&=\frac{H_{0}}{D'(z)},\label{eq:H_from_D}\\
q(z)&=-\frac{D''(z)}{D'(z)}(1+z)-1 .\label{eq:q_from_D}
\end{align}
The jerk parameter follows analogously from $D'''$; explicitly, defining $x\equiv(1+z)D''/D'$ and $y\equiv(1+z)^{2}D'''/D'$, one has $q=-1-x$ and
\begin{equation}
j=q(2q+1)+(1+z)\frac{dq}{dz}=1+2x+3x^{2}-y .
\label{eq:j_from_D}
\end{equation}
An arbitrary offset in the distance moduli (equivalently, in the assumed $H_{0}$ or absolute magnitude) rescales $D$ by a constant, which leaves $q$ and $j$ unchanged; we therefore quote $H(z)/H_{0}$ normalized, sample by sample, by the reconstructed value at $z=0$. For the $H(z)$ data of Sec.~\ref{sec:data} the GP is applied directly to $H$, and $q=-1+(1+z)H'/H$, $j=1-2(1+z)H'/H+(1+z)^{2}\big[(H'/H)^{2}+H''/H\big]$, so that only two derivatives are needed. This is an important structural feature of the method: all the cosmography, and through Eq. \eqref{eq:Q_cosmography}, the interaction itself derives from successive derivatives of one GP reconstruction, so that the error budget is internally consistent and no external calibration is required beyond $H_{0}$.

\begin{figure*}[htbp!]
\includegraphics[width=0.95\textwidth]{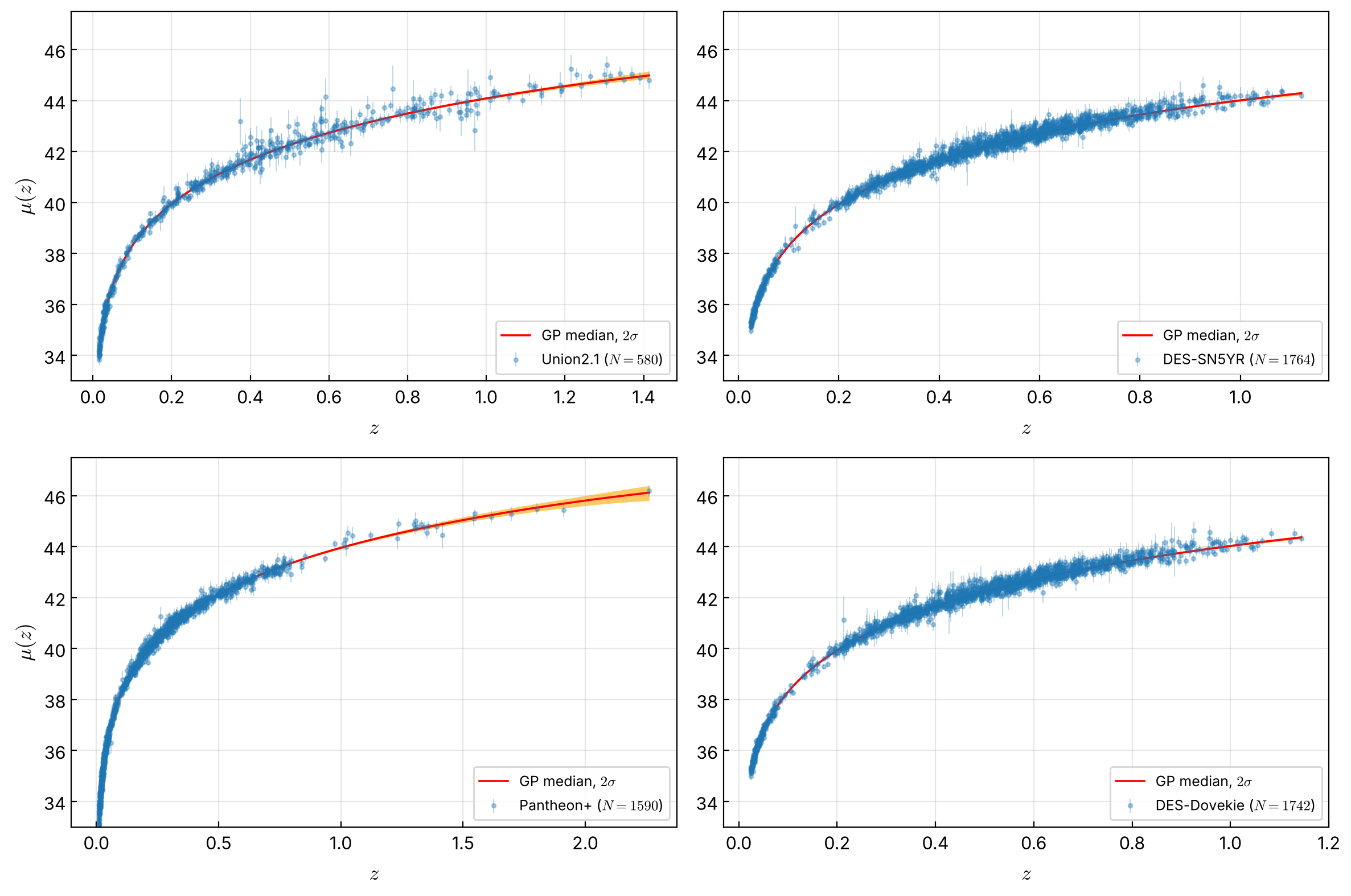}
\caption{SN Ia distance modulus obtained from the GP reconstruction of the normalized comoving distance $D(z)$, marginalized over the hyperparameters (red line: median; orange: $2\sigma$ band), for the Union2.1, DES-SN5YR, Pantheon+ and DES-Dovekie compilations, obtained with the full covariance of each sample (diagonal errors for Union2.1). For clarity, SNe with $\sigma_{\mu}>1$ mag (photometrically classified DES candidates with low Ia probability, which carry negligible weight) are not plotted.}
\label{fig:mu}
\end{figure*}

\subsection{Data}
\label{sec:data}

\emph{Supernovae.} We use the five SN Ia compilations summarized in Table~\ref{tab:data}, as distributed with the \texttt{Cobaya} code \cite{Cobaya}. (a) Union2.1 \cite{Suzuki2012}: 580 SNe in $0.015\le z\le1.414$, with distance moduli computed for $h=0.7$; we use the diagonal uncertainties, since the publicly distributed covariance with systematics is marginalized over the absolute magnitude and cannot be inverted back into a covariance matrix. (b) DES-SN5YR \cite{DESSN}: 1829 SNe (1635 photometrically classified DES SNe plus 194 low-redshift SNe), $z\le1.12$, with the full statistical plus systematic covariance. We discard the objects with fractional uncertainty $\sigma_{\mu}/\mu\ge0.1$; these are photometric candidates with a low probability of being SNe Ia, whose uncertainties are inflated by the BEAMS weighting, and they carry a negligible statistical weight. (c) DES-Dovekie \cite{Popovic2026}: the DES-SN5YR sample re-analysed with the Dovekie recalibration, 1820 SNe with full covariance, to which we apply the same cut. (d) Pantheon+ \cite{Scolnic2022,Brout2022}: 1701 light curves of 1550 spectroscopically confirmed SNe Ia with full covariance; we keep $z_{\rm HD}>0.01$ to avoid the regime dominated by peculiar velocities, and use $\mu=m_{B,\rm corr}-M$ with the SH0ES value of $M$ (which only fixes the irrelevant normalization of $D$). (e) Union3 \cite{Rubin2025}: 2087 SNe analysed within the UNITY1.5 framework and released as 22 binned distance moduli with full covariance, reaching $z=2.26$.

\emph{Expansion rate and the role of BAO.} BAO surveys measure $D_{M}/r_{d}$ and $D_{H}/r_{d}=c/(Hr_{d})$, the latter being in principle the most direct input for Eq.~\eqref{eq:Q_general_wz}. Three features limit their use as a stand-alone data set for the present method. First, DESI DR2 provides $D_{H}/r_{d}$ at only six effective redshifts between $z=0.51$ and $z=2.33$ \cite{DESI2025}, too few and too widely spaced to constrain a second derivative of $H$ without a strong prior, and none of them lies in the range $z\lesssim0.5$ where the onset of acceleration and the sign of $Q_{0}$ are decided. Second, the conversion of $D_{H}/r_{d}$ into $H(z)$ requires the sound horizon $r_{d}$, which is fixed by pre-recombination physics and therefore reintroduces a model assumption (alternatively, combining BAO with SNe requires the relative calibration $H_{0}r_{d}$ as an extra parameter \cite{Benisty2024}). Third, combining distance and expansion-rate measurements in a single GP requires modelling the cross-covariance between $D$ and its derivative, which we defer to future work. In this revision we therefore use BAO in the most conservative way: we combine the six DESI DR2 values of $D_{H}/r_{d}$, converted into $H(z)$ with the Planck 2018 value $r_{d}=147.09\pm0.26$ Mpc \cite{Planck2018} (its uncertainty being propagated as a fully correlated term), with 26 cosmic chronometer measurements \cite{Simon2005,Stern2010,Moresco2012,Moresco2015,Moresco2016}: the 15 measurements based on the BC03 stellar population models, with the full covariance of Ref.~\cite{Moresco2020}, which includes the systematics of stellar population synthesis, and 11 further measurements with diagonal errors, as compiled in Ref.~\cite{Moresco2022}. This CC+DESI DR2 set reaches $z=2.33$, requires only $H''$, i.e. one derivative less than the SN pipeline, and is independent of the SN systematics; its own systematics are those of the stellar population modelling and of the $r_{d}$ calibration. For the same reason, constraints on interacting scenarios from CC alone have been obtained in Ref.~\cite{Nunes2016}.
\begin{table}[htbp!]
\centering
\small
\begin{tabular}{lccccc}
\hline\hline
\textbf{Sample} & \textbf{Size} & \textbf{Used} & $z$ range & $z_{90}$ & Covariance \\ \hline
Union2.1     & 580  & 580  & 0.015--1.414 & 0.84 & diagonal \\
DES-SN5YR    & 1829 & 1764 & 0.025--1.121 & 0.75 & full \\
DES-Dovekie  & 1820 & 1742 & 0.025--1.144 & 0.76 & full \\
Pantheon+    & 1701 & 1590 & 0.010--2.261 & 0.56 & full \\
Union3 (binned) & 22 & 22  & 0.050--2.262 & 1.22 & full \\
CC           & 26   & 26   & 0.090--1.965 & 1.53 & full$+$diag. \\
DESI DR2 $D_{H}/r_{d}$ & 6 & 6 & 0.510--2.330 & 1.53 & full \\
\hline\hline
\end{tabular}
\caption{Data sets used in this work, number of points retained after the cuts described in the text, and redshift $z_{90}$ below which $90\%$ of the points of each sample lie, which sets the upper end of the trusted range (Sec.~\ref{sec:gp_method}); for CC and DESI DR2, $z_{90}$ refers to the combined set.}
\label{tab:data}
\end{table}
For consistency, it is desirable that the marginal likelihood \eqref{eq:mgl} to be independent of the initial guess for the hyperparameters.  Given that it can present local maxima, the trained hyperparameters may depend on the initial guess. In order to turn around such inconvenience, we explored several starting values and verify that the posterior hyperparameters converge independently of the initial guess. We use a derivative-free (Nelder--Mead) maximization in $(\ln\sigma_{f},\ln\ell)$, since the absolute value of Eq.~\eqref{eq:mgl} is $\mathcal{O}(10^{3})$ while its variation near the maximum is $\mathcal{O}(1)$, so that finite-difference gradients are unreliable. Table~\ref{tab:hpm} reports the resulting values. For $\mu(z)$ they agree with those found with \texttt{GaPP} for the same data ($\sigma_{f}=37.74$, $\ell=0.19$ for Union2.1 and $\sigma_{f}=37.30$, $\ell=0.21$ for DES-SN5YR). For $D(z)$, the marginal likelihood turns out to be remarkably flat along a ridge in the $(\sigma_{f},\ell)$ plane: for Pantheon+, $\ln p$ changes by less than $1.6$ when $\ell$ varies between $1$ and $4$, with $\sigma_{f}$ adjusted accordingly, and the reconstructed third derivative depends appreciably on where along this ridge the hyperparameters are placed, in line with the known sensitivity of GP derivatives to the kernel and to the hyperparameters \cite{Shafieloo2012,SeikelClarkson2013}. We therefore also consider reconstructions marginalized over the hyperparameters, in which $(\ln\sigma_{f},\ln\ell)$ are sampled from the normalized marginal likelihood evaluated on a grid ($0.1\le\sigma_{f}\le50$, $0.3\le\ell\le10$ for $D$), with flat priors in the logarithms, and the GP samples of each draw are combined. In what follows we refer to the two procedures as ML-II (maximum marginal likelihood, as in \texttt{GaPP}) and marginalized. The posterior medians and $68\%$ intervals of $\sigma_{f}$ and $\ell$ in the marginalized reconstructions are also listed in Table~\ref{tab:hpm}; their width reflects the flatness of the marginal likelihood.

\emph{Trusted redshift range.} The derivatives of a GP reconstruction at a given redshift are constrained by the data only if there are data on both sides of that redshift. Beyond the bulk of a sample, the reconstruction relaxes towards the zero prior mean over a correlation length $\ell\simeq2$--$3$ (Table~\ref{tab:hpm}), larger than the gaps between the remaining points. There $D''$ and $D'''$, and hence $q$, $j$, $Q$ and the heat capacities, are controlled by the prior rather than by the data, and the relaxation, which bends $D(z)$ downwards, pushes $q$ and $j$ upwards. We therefore define for each sample a trusted range $z\le z_{90}$, where $z_{90}$ is the redshift below which $90\%$ of its data points lie (for Union3, of the 22 binned distances; for CC+DESI DR2, of the 32 combined measurements); the values are listed in Table~\ref{tab:data}. The reconstructions use all the data, but the quantities that involve derivatives are drawn with solid lines for $z\le z_{90}$ and with dashed lines beyond, and our conclusions refer to $z\le z_{90}$ only. This criterion depends only on the redshift distribution of each data set.
\begin{table}[htbp!]
\centering
\small
\begin{tabular}{llccccc}
\hline\hline
 & & \multicolumn{3}{c}{ML-II} & \multicolumn{2}{c}{Marginalized} \\
Sample & GP on & $\sigma_{f}$ & $\ell$ & $\chi^{2}/N$ & $\sigma_{f}$ & $\ell$ \\ \hline
Union2.1     & $\mu(z)$ & 38.64 & 0.185 & 1.00 & -- & -- \\
             & $D(z)$   & 1.67 & 2.25 & 0.93 & $2.2^{+4.1}_{-1.2}$ & $2.6^{+2.3}_{-1.1}$ \\
DES-SN5YR    & $\mu(z)$ & 36.77 & 0.215 & 0.93 & -- & -- \\
             & $D(z)$   & 1.97 & 2.89 & 0.91 & $2.2^{+3.9}_{-1.2}$ & $2.8^{+2.1}_{-1.3}$ \\
DES-Dovekie  & $\mu(z)$ & 38.77 & 0.217 & 0.94 & -- & -- \\
             & $D(z)$   & 2.17 & 3.07 & 0.92 & $2.5^{+4.4}_{-1.4}$ & $3.0^{+2.2}_{-1.4}$ \\
Pantheon+    & $\mu(z)$ & 43.87 & 0.147 & 0.89 & -- & -- \\
             & $D(z)$   & 1.46 & 2.00 & 0.88 & $1.8^{+3.3}_{-1.0}$ & $2.2^{+1.7}_{-0.9}$ \\
Union3       & $\mu(z)$ & 33.39 & 0.316 & 0.47 & -- & -- \\
             & $D(z)$   & 1.91 & 2.54 & 1.03 & $2.4^{+4.5}_{-1.4}$ & $2.7^{+2.3}_{-1.2}$ \\
CC+DESI & $H(z)$ & 290 & 3.68 & 0.54 & $358^{+503}_{-179}$ & $3.9^{+2.9}_{-1.6}$ \\
\hline\hline
\end{tabular}
\caption{Hyperparameters of the GP reconstructions. ML-II: values at the maximum of the marginal likelihood \eqref{eq:mgl} and $\chi^{2}$ of the posterior mean with respect to the full data covariance, divided by the number of points $N$. Marginalized: median and $68\%$ interval of the hyperparameter posterior (flat priors in $\ln\sigma_{f}$ and $\ln\ell$) used in the marginalized reconstructions. The GP on $\mu(z)$ is included only for comparison with \texttt{GaPP}. For the Union3 bins and for the $\mu(z)$ fits the offset of the distance moduli is absorbed in the GP; $\sigma_{f}$ for $H(z)$ is in km\,s$^{-1}$\,Mpc$^{-1}$.}
\label{tab:hpm}
\end{table}

\section{Results}
\label{sec:results}

\subsection{Distance modulus and comoving distance}
\label{sec:res_D}

\begin{figure*}[htbp!]
\includegraphics[width=0.85\textwidth]{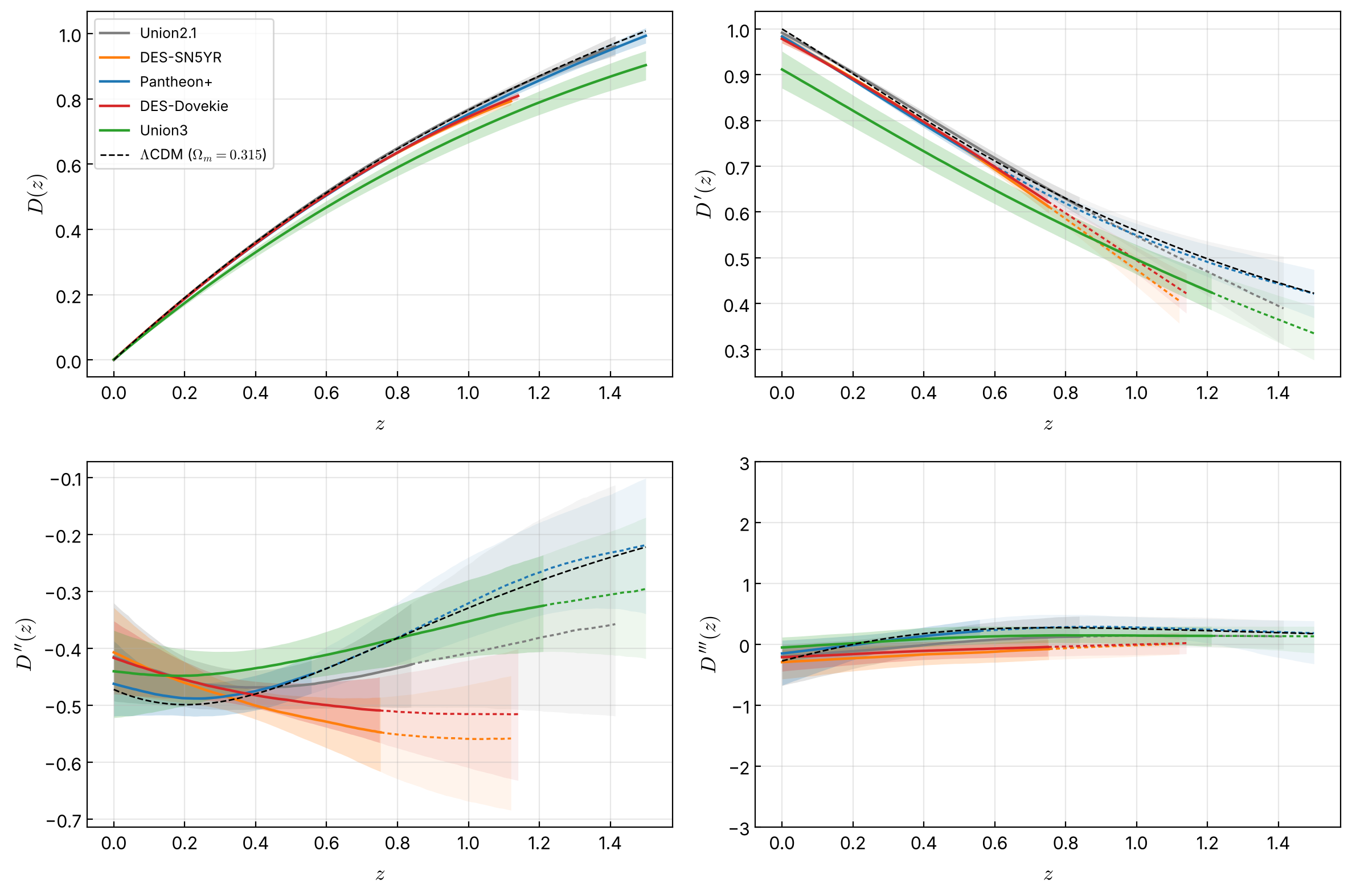}
\caption{Reconstructed normalized comoving distance $D(z)$ and its first three derivatives (marginalized over the GP hyperparameters, $68\%$ bands) for the Union2.1, DES-SN5YR, Pantheon+, DES-Dovekie and Union3 compilations. The dashed line is flat $\Lambda$CDM with $\Omega_{m}=0.315$ \cite{Planck2018}. The normalization of $D$ depends on the assumed absolute magnitude and does not affect $q$, $j$ or $Q/H^{3}$. For the derivatives, solid lines and darker bands correspond to the trusted range $z\le z_{90}$ and dashed lines and lighter bands to $z>z_{90}$ (Sec.~\ref{sec:gp_method}).}
\label{fig:Dl}
\end{figure*}

Figure \ref{fig:mu} shows the reconstructed distance modulus for four of the compilations. The Union 2.1 sample extends further in redshift than DES-SN5YR, reaching $z\simeq1.4$, but its points become increasingly sparse and scattered at high redshift, producing a large uncertainty precisely at redshift values required to reconstruct the second derivative of this observable. The DES-5yr sample provides a denser set of measurements along a shorter redshift range than for Union 2.1 with $z\lesssim1.2$. DES-Dovekie shares the redshift coverage of DES-SN5YR, while Pantheon+ extends to $z=2.26$ but is dominated by low-redshift objects: only 30 of its SNe lie above $z=0.8$, and a single one, at $z=2.26$, above $z=1.91$. For this reason we show the derived quantities of Pantheon+ up to $z=1.5$, as for the binned Union3 distances, and its trusted range ends at $z_{90}=0.56$ (Table~\ref{tab:data}). The distance modulus in Fig.~\ref{fig:mu} is obtained from the reconstruction of $D(z)$, which is the one used for all the derived quantities. A GP applied directly to $\mu(z)$ (Table~\ref{tab:hpm}) needs a short correlation length, $\ell\simeq0.15$--$0.3$, to follow the steep rise of $\mu$ at $z\lesssim0.1$, where a large fraction of the SNe lie, and with such an $\ell$ it oscillates where the data are sparse, as happens for Pantheon+ at $z\gtrsim0.8$; the reconstruction of $D(z)$, with $\ell\simeq2$--$3$, does not show this behavior. All the compilations provide separate but complementary posterior GPs of the comoving distance $D(z)$, as shown in Fig.~\ref{fig:Dl}. These distributions turn out to be useful for analyzing the statistical consistency of the reconstruction $Q(z)$ and for assessing the appearance of possible tensions. Up to the first derivative the reconstructions are mutually consistent and follow $\Lambda$CDM closely; differences appear in $D''$ and, especially, in $D'''$, which is the input of the jerk parameter.

\subsection{Cosmographic parameters}
\label{sec:res_cosmo}

\begin{figure*}[htb]
\includegraphics[width=\textwidth]{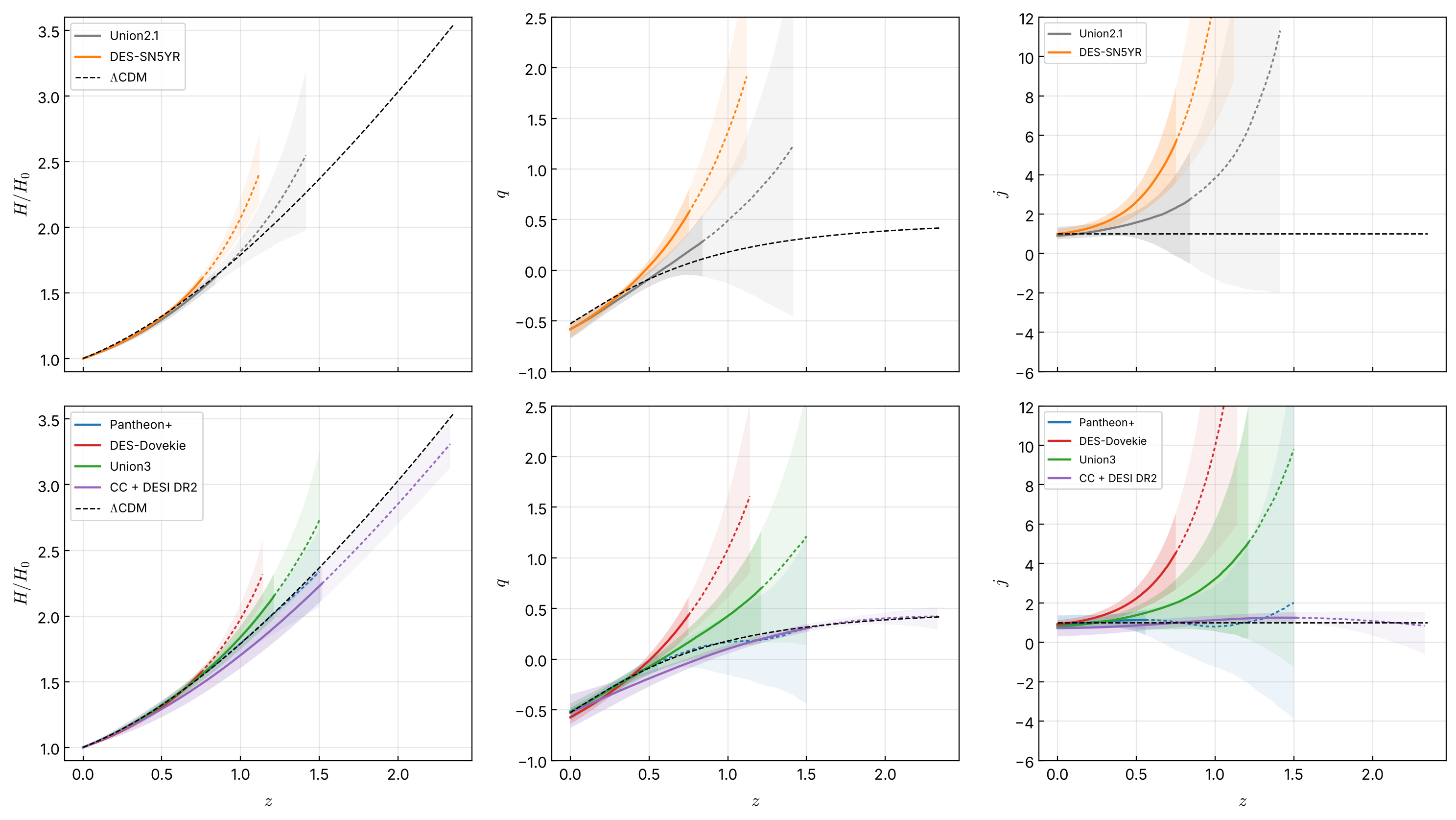}
\caption{Reconstructed $H(z)/H_{0}$, $q(z)$ and $j(z)$ ($68\%$ bands, marginalized over the hyperparameters). Upper row: Union2.1 and DES-SN5YR. Lower row: Pantheon+, DES-Dovekie, Union3 and CC+DESI DR2. Black dashed lines: flat $\Lambda$CDM with $\Omega_{m}=0.315$. Solid lines and darker bands: trusted range $z\le z_{90}$; dashed lines and lighter bands: $z>z_{90}$ (Sec.~\ref{sec:gp_method}).}
\label{fig:cosmo}
\end{figure*}

\begin{figure*}[htb]
\includegraphics[width=0.85\textwidth]{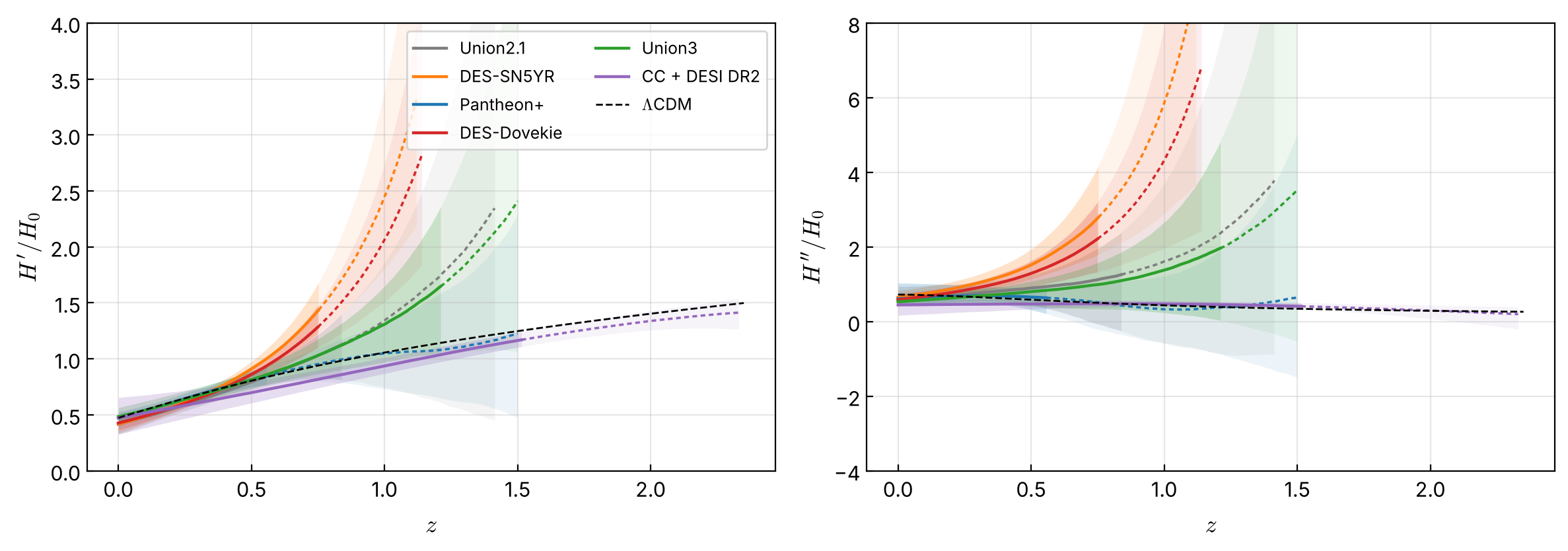}
\caption{First and second derivatives of the Hubble parameter, in units of $H_{0}$, mapped from the reconstructions of $D(z)$ (SNe) and of $H(z)$ (CC+DESI DR2). Solid lines and darker bands: trusted range $z\le z_{90}$; dashed lines and lighter bands: $z>z_{90}$ (Sec.~\ref{sec:gp_method}).}
\label{fig:Hpp}
\end{figure*}

Figure \ref{fig:cosmo} displays the reconstructed Hubble, deceleration, and jerk parameters, while Fig. \ref{fig:Hpp} shows the first and second derivatives of $H(z)$ that appear in Eq. \eqref{eq:Q_general_wz}. The Hubble constant is not an output of this procedure; it enters as an input through the definition \eqref{eq:D} of the normalized comoving distance and reappears trivially in $H(z)=H_{0}/D'(z)$, so what the supernovae actually determine is the \emph{shape} $H(z)/H_{0}$ and not its absolute scale. This recovers the well-known fact that an uncalibrated sample of Type Ia supernovae cannot by itself determine $H_{0}$, because it is fully degenerated with the absolute magnitude of the standard candles. Accordingly, we use $H(z)$ in units of $H_{0}$ throughout and, in Sec.~\ref{sec:res_Q}, the interaction in units of $H_{0}^{3}$. Unless stated otherwise, the figures show the reconstructions marginalized over the GP hyperparameters, which propagate the uncertainty of the hyperparameters; the ML-II values are quoted for comparison.
Fortunately, this has no impact on our conclusions. In Eqs. \eqref{eq:q_from_D} and those that follow, the deceleration and jerk parameters are defined as \emph{ratios} of derivatives of $D(z)$, so that $H_{0}$ cancels out exactly, as a result, they are truly calibration-independent outputs of the reconstruction. The same holds for the dimensionless quantity $Q/H^{3}$, which according to Eq. \eqref{eq:Q_cosmography} depends solely on $q$ and $j$, as well as for the stability condition \eqref{eq:stability_criterion}.

Given this, three aspects are noteworthy. First, all the data sets yield compatible expansion histories at low redshift, with a present deceleration parameter $q_{0}=-0.58^{+0.07}_{-0.09}$ (Union2.1), $-0.58^{+0.07}_{-0.08}$ (DES-SN5YR), $-0.53^{+0.05}_{-0.07}$ (Pantheon+), $-0.57^{+0.06}_{-0.06}$ (DES-Dovekie), $-0.52^{+0.08}_{-0.07}$ (Union3), and $-0.53^{+0.18}_{-0.15}$ (CC+DESI DR2), and a transition redshift $z_{t}=0.57^{+0.10}_{-0.07}$, $0.48^{+0.05}_{-0.03}$, $0.59^{+0.23}_{-0.10}$, $0.51^{+0.05}_{-0.04}$, $0.58^{+0.15}_{-0.08}$ and $0.81^{+0.09}_{-0.09}$, respectively, consistent with a recent onset of acceleration. These values, together with the jerk parameter and the stability combination discussed below, are collected in Table~\ref{tab:cosmo}, where they are compared with the $w$CDM and $w_{0}w_{a}$CDM fits discussed in Sec.~\ref{sec:res_Q} and with flat $\Lambda$CDM. For Pantheon+, $z_{t}$ lies slightly above the end of its trusted range, $z_{90}=0.56$.

\begin{figure*}[htb]
\includegraphics[width=0.9\textwidth]{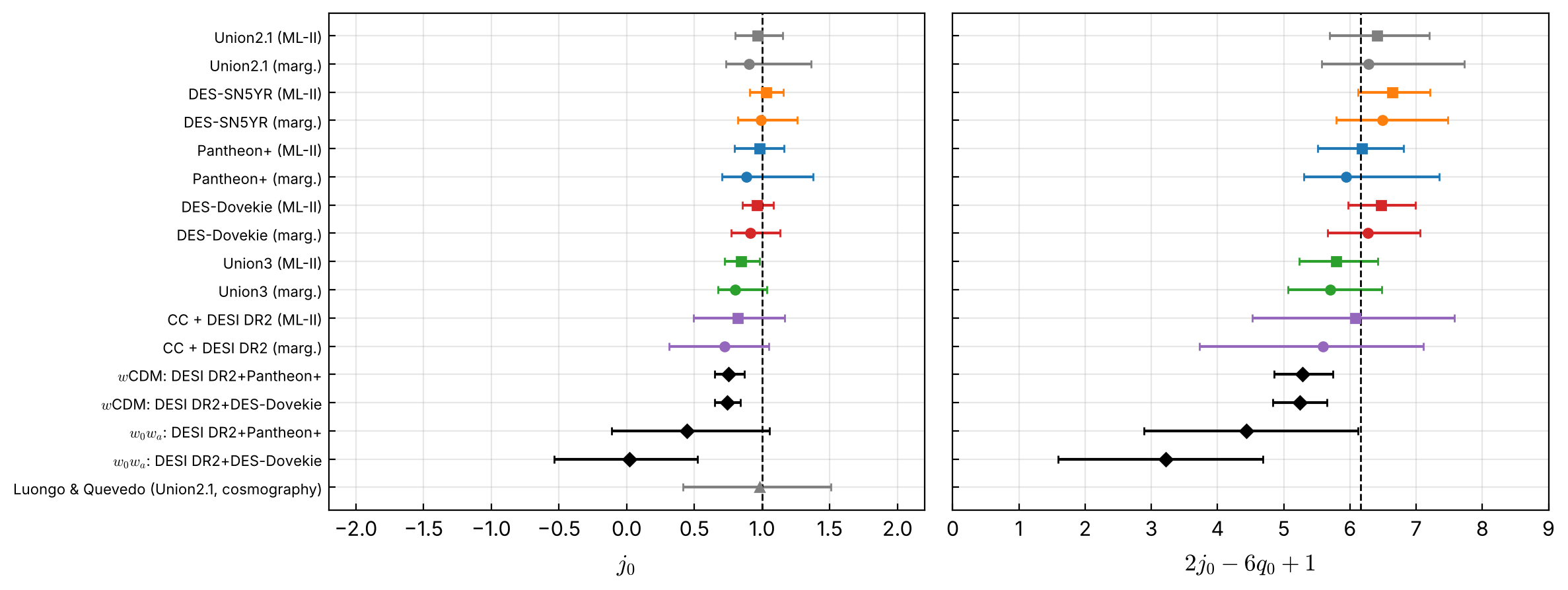}
\caption{Present-day values of the jerk parameter and of the stability combination $2j_{0}-6q_{0}+1$ ($68\%$ intervals). Squares: ML-II; circles: marginalized over the GP hyperparameters. Diamonds: $w$CDM and $w_{0}w_{a}$CDM fits to DESI DR2 BAO and SNe obtained with \texttt{Cobaya}, read as interacting models with $\omega_{d}=-1$ (Sec.~\ref{sec:res_Q}). Triangle: third-order cosmography of Union2.1 \cite{Luongo2014}. Dashed lines: flat $\Lambda$CDM with $\Omega_{m}=0.315$.}
\label{fig:z0}
\end{figure*}

Second, the present value of the jerk parameter is consistent with the $\Lambda$CDM value $j=1$ for all the compilations: $j_{0}=0.90^{+0.47}_{-0.17}$ (Union2.1), $0.99^{+0.27}_{-0.17}$ (DES-SN5YR), $0.89^{+0.50}_{-0.18}$ (Pantheon+), $0.91^{+0.22}_{-0.14}$ (DES-Dovekie), $0.80^{+0.24}_{-0.12}$ (Union3), and $0.72^{+0.33}_{-0.41}$ (CC+DESI DR2). The ML-II reconstructions give the same central values with narrower intervals, which neglect the uncertainty of the hyperparameters, e.g. $j_{0}=0.98^{+0.18}_{-0.19}$ for Pantheon+ and $0.96^{+0.12}_{-0.11}$ for DES-Dovekie (Fig.~\ref{fig:z0}). The interval is asymmetric because, along the flat ridge of the marginal likelihood, shorter correlation lengths allow larger values of $D'''$. For Pantheon+, the marginal likelihood of $D(z)$ has a second, nearly degenerate maximum at $\ell\simeq0.9$, whose weight relative to the main one at $\ell\simeq2$ is decided by the few SNe above $z=1.5$: removing the single object at $z=2.26$ moves the ML-II solution to $\ell=0.92$ and the marginalized value to $j_{0}=1.70^{+1.91}_{-0.90}$, still consistent with unity but much less precise. The value of $j_{0}$ from Pantheon+ is therefore the least robust of the set, whereas those from DES-Dovekie and Union3 change by at most $\simeq0.1$ when their data above $z=0.85$ and $z=1$, respectively, are removed.

Third, beyond $z=0$ the reconstructions of $j$ differ among the compilations. Within their trusted ranges, Pantheon+ ($z\le0.56$) and CC+DESI DR2 ($z\le1.53$) remain close to $j=1$, whereas DES-SN5YR, DES-Dovekie, Union2.1 and Union3 show $j$ rising above unity, accompanied by a faster increase of $q$. Beyond $z_{90}$ (dashed lines) this rise becomes steep, as expected from the relaxation of the GP towards its prior near the upper edge of the data, to which the third derivative is the most sensitive quantity \cite{Shafieloo2012,SeikelClarkson2013}. Within the trusted ranges, only for DES-SN5YR does the $95\%$ band exclude $j=1$, for $0.45\lesssim z\le0.75$, i.e. in the upper part of its trusted range; for its recalibrated version, DES-Dovekie, as well as for the other data sets, $j=1$ remains within the $95\%$ band for $z\le z_{90}$. We therefore do not regard this feature as robust.
\begin{table}[htbp!]
\centering
\footnotesize
\begin{tabular}{llcccc}
\hline\hline
Sample & & $q_{0}$ & $j_{0}$ & $z_{t}$ & $S_{0}$ \\ \hline
Union2.1     & marg. & $-0.58^{+0.07}_{-0.09}$ & $0.90^{+0.47}_{-0.17}$ & $0.57^{+0.10}_{-0.07}$ & $6.29^{+1.45}_{-0.71}$ \\
             & ML-II & $-0.58^{+0.07}_{-0.07}$ & $0.97^{+0.19}_{-0.17}$ & $0.56^{+0.10}_{-0.06}$ & $6.41^{+0.79}_{-0.72}$ \\
DES-SN5YR    & marg. & $-0.58^{+0.07}_{-0.08}$ & $0.99^{+0.27}_{-0.17}$ & $0.48^{+0.05}_{-0.03}$ & $6.49^{+0.99}_{-0.70}$ \\
             & ML-II & $-0.60^{+0.05}_{-0.05}$ & $1.03^{+0.13}_{-0.12}$ & $0.47^{+0.04}_{-0.03}$ & $6.64^{+0.57}_{-0.53}$ \\
Pantheon+    & marg. & $-0.53^{+0.05}_{-0.07}$ & $0.89^{+0.50}_{-0.18}$ & $0.59^{+0.23}_{-0.10}$ & $5.94^{+1.42}_{-0.64}$ \\
             & ML-II & $-0.54^{+0.05}_{-0.05}$ & $0.98^{+0.18}_{-0.19}$ & $0.56^{+0.14}_{-0.08}$ & $6.18^{+0.64}_{-0.67}$ \\
DES-Dovekie  & marg. & $-0.57^{+0.06}_{-0.06}$ & $0.91^{+0.22}_{-0.14}$ & $0.51^{+0.05}_{-0.04}$ & $6.27^{+0.79}_{-0.62}$ \\
             & ML-II & $-0.59^{+0.05}_{-0.05}$ & $0.96^{+0.12}_{-0.11}$ & $0.50^{+0.04}_{-0.03}$ & $6.47^{+0.53}_{-0.50}$ \\
Union3       & marg. & $-0.52^{+0.08}_{-0.07}$ & $0.80^{+0.24}_{-0.12}$ & $0.58^{+0.15}_{-0.08}$ & $5.70^{+0.78}_{-0.65}$ \\
             & ML-II & $-0.52^{+0.06}_{-0.07}$ & $0.84^{+0.14}_{-0.12}$ & $0.56^{+0.09}_{-0.06}$ & $5.79^{+0.63}_{-0.56}$ \\
CC+DESI & marg. & $-0.53^{+0.18}_{-0.15}$ & $0.72^{+0.33}_{-0.41}$ & $0.81^{+0.09}_{-0.09}$ & $5.59^{+1.52}_{-1.87}$ \\
             & ML-II & $-0.57^{+0.15}_{-0.14}$ & $0.82^{+0.35}_{-0.33}$ & $0.81^{+0.08}_{-0.08}$ & $6.08^{+1.51}_{-1.57}$ \\
\hline
$w$CDM & PP & $-0.46^{+0.04}_{-0.04}$ & $0.75^{+0.12}_{-0.10}$ & $0.68^{+0.02}_{-0.03}$ & $5.28^{+0.46}_{-0.43}$ \\
$w$CDM & DD & $-0.46^{+0.04}_{-0.03}$ & $0.74^{+0.10}_{-0.10}$ & $0.67^{+0.02}_{-0.02}$ & $5.25^{+0.41}_{-0.41}$ \\
$w_{0}w_{a}$CDM & PP & $-0.43^{+0.08}_{-0.08}$ & $0.44^{+0.61}_{-0.56}$ & $0.70^{+0.04}_{-0.05}$ & $4.43^{+1.69}_{-1.54}$ \\
$w_{0}w_{a}$CDM & DD & $-0.37^{+0.09}_{-0.07}$ & $0.02^{+0.51}_{-0.55}$ & $0.72^{+0.04}_{-0.04}$ & $3.22^{+1.47}_{-1.62}$ \\
$\Lambda$CDM & Planck & $-0.53$ & $1$ & $0.63$ & $6.17$ \\
\hline\hline
\end{tabular}
\caption{Present-day deceleration and jerk parameters, transition redshift and stability combination $S_{0}\equiv2j_{0}-6q_{0}+1$ ($68\%$ intervals) from the GP reconstructions, marginalized over the hyperparameters (marg.) or with the ML-II hyperparameters, compared with the $w$CDM and $w_{0}w_{a}$CDM fits obtained with \texttt{Cobaya} (Sec.~\ref{sec:res_Q}) to DESI DR2 BAO combined with Pantheon+ (PP) or DES-Dovekie (DD), and with flat $\Lambda$CDM with $\Omega_{m}=0.315$ \cite{Planck2018}. For $\omega_{d}=-1$, $Q_{0}/H_{0}^{3}=2(1-j_{0})$. For Pantheon+, $z_{t}$ lies slightly above $z_{90}=0.56$.}
\label{tab:cosmo}
\end{table}

\subsection{The reconstructed interaction term}
\label{sec:res_Q}

\begin{figure*}[htb]
\includegraphics[width=0.9\textwidth]{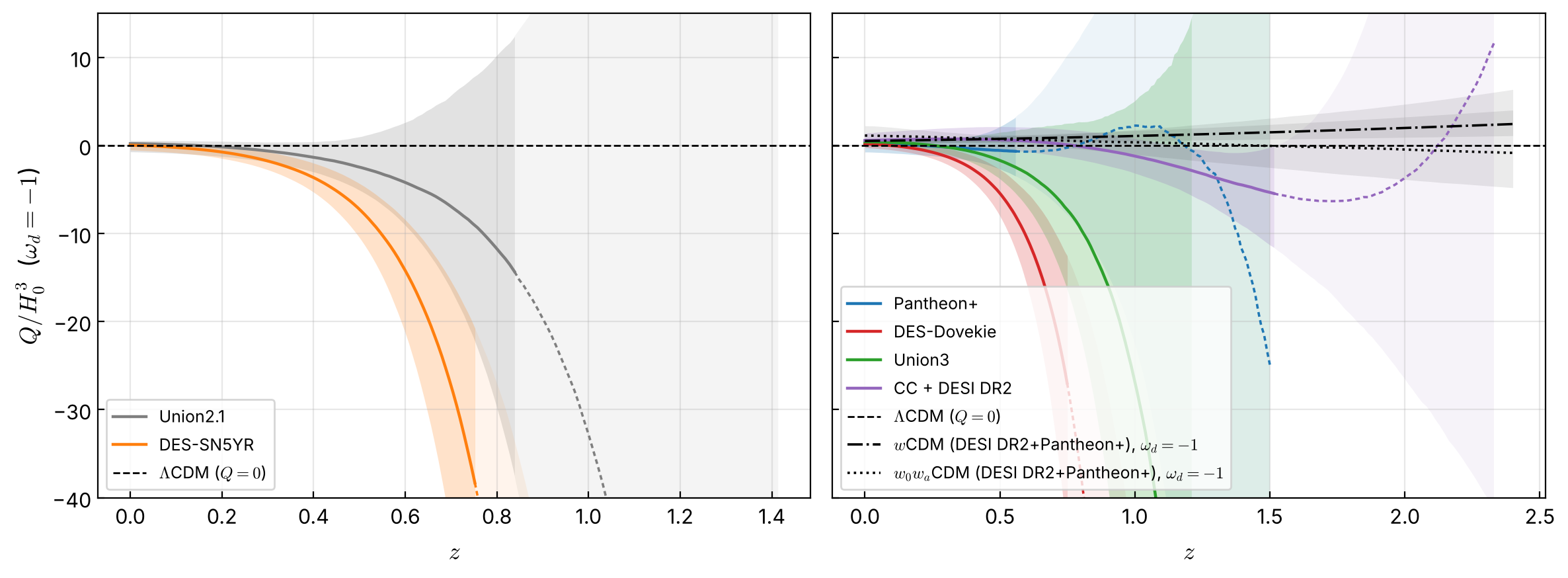}
\caption{Reconstructed interaction term $Q/H_{0}^{3}$ for $\omega_{d}=-1$ ($68\%$ bands, marginalized over the hyperparameters). Left: Union2.1 and DES-SN5YR; right: Pantheon+, DES-Dovekie, Union3 and CC+DESI DR2. The dot-dashed and dotted curves (with grey $68\%$ bands) are the couplings implied, through the dark degeneracy, by the $w$CDM and $w_{0}w_{a}$CDM fits to DESI DR2 BAO and Pantheon+ (Sec.~\ref{sec:res_Q}). For the reconstructions, solid lines and darker bands: trusted range $z\le z_{90}$; dashed lines and lighter bands: $z>z_{90}$ (Sec.~\ref{sec:gp_method}).}
\label{fig:Q}
\end{figure*}

Figure~\ref{fig:Q} shows the reconstruction of $Q(z)/H_{0}^{3}=2E^{3}(1-j)$ for $\omega_{d}=-1$, where $E=H/H_{0}$. Since a non-zero $Q$ is equivalent to $j\neq1$, the conclusions of the previous subsection carry over directly. At the present epoch,
$Q_{0}/H_{0}^{3}=0.20^{+0.33}_{-0.93}$ (Union2.1), $0.02^{+0.34}_{-0.55}$ (DES-SN5YR), $0.23^{+0.36}_{-0.99}$ (Pantheon+), $0.17^{+0.29}_{-0.43}$ (DES-Dovekie), $0.40^{+0.25}_{-0.47}$ (Union3) and $0.56^{+0.82}_{-0.66}$ (CC+DESI DR2): the data are consistent with no interaction today, and the sign of $Q_{0}$ is not determined (the posterior probability of $Q_{0}>0$ ranges between $0.52$ and $0.81$). The central values lean towards $Q_{0}>0$, i.e. energy flowing from dark energy to dark matter, which is the direction preferred by the second law when $T_{d}>T_{m}$ (Sec.~\ref{sec:second_law}), but not significantly. At higher redshift, the DES and Union compilations show $Q<0$, mirroring the rise of $j$ discussed above; as for $j$, within the trusted ranges $Q=0$ is excluded at $95\%$ confidence only by DES-SN5YR, for $0.45\lesssim z\le0.75$, and not by DES-Dovekie or the other data sets.

It is instructive to read a parametric fit through the same lens. Using \texttt{Cobaya} \cite{Cobaya} with \texttt{CAMB} \cite{CAMB}, we fitted flat $w$CDM and $w_{0}w_{a}$CDM models to DESI DR2 BAO \cite{DESI2025} combined with either Pantheon+ or DES-Dovekie, with a BBN prior $\Omega_{b}h^{2}=0.02218\pm0.00055$. For constant $w$ we find $w=-0.916^{+0.039}_{-0.041}$ ($\Omega_{m}=0.298^{+0.008}_{-0.010}$) with Pantheon+ and $w=-0.911\pm0.039$ with DES-Dovekie, and for $w_{0}w_{a}$CDM $(w_{0},w_{a})=(-0.885^{+0.062}_{-0.059},-0.23\pm0.44)$ and $(-0.843^{+0.073}_{-0.063},-0.57^{+0.45}_{-0.46})$, respectively. By the dark degeneracy of Sec.~\ref{sec:general_w}, each of these non-interacting backgrounds is also an interacting model with $\omega_{d}=-1$ and $Q=2H^{3}(1-j)$. For constant $w$, $j=1+\tfrac{9}{2}w(1+w)\Omega_{\rm DE}(z)$, so that the $w$CDM fit with Pantheon+ corresponds to $j_{0}=0.75^{+0.12}_{-0.10}$ and $Q_{0}/H_{0}^{3}=0.50^{+0.21}_{-0.24}$: a quintessence-like background is the same thing as a vacuum energy decaying into dark matter. These values (Figs.~\ref{fig:z0} and \ref{fig:Q}) lie within the $1\sigma$ ranges of the non-parametric reconstructions, which therefore cannot discriminate between $\Lambda$CDM and the mild departure preferred by the combination of BAO and SNe.

\begin{figure*}[htb!]
\includegraphics[width=\textwidth]{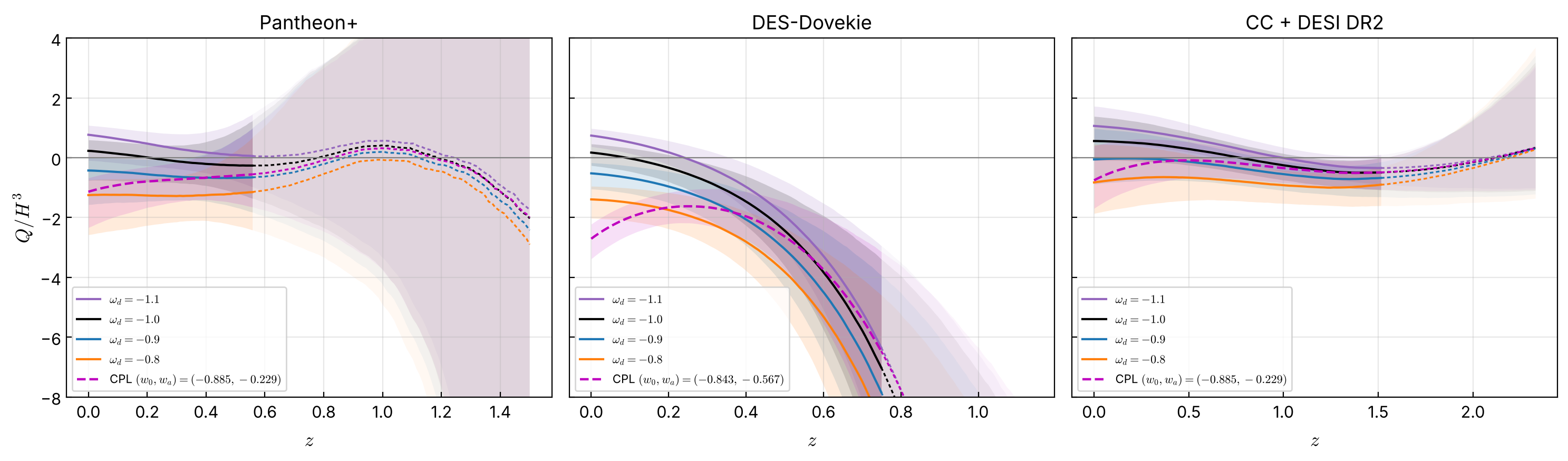}
\caption{Dimensionless interaction $Q/H^{3}$ for constant intrinsic equations of state $\omega_{d}=-1.1,-1,-0.9,-0.8$ ($68\%$ bands, marginalized), for Pantheon+, DES-Dovekie and CC+DESI DR2. The magenta curves correspond to the intrinsic CPL equation of state $\omega_{d}(z)=w_{0}+w_{a}z/(1+z)$ described in the text. Darker bands and continuous (long-dashed for CPL) lines: trusted range $z\le z_{90}$; lighter bands and short-dashed lines: $z>z_{90}$ (Sec.~\ref{sec:gp_method}).}
\label{fig:Qw}
\end{figure*}

The same degeneracy controls the dependence on the intrinsic equation of state. Figure~\ref{fig:Qw} shows $Q/H^{3}$ obtained from Eq.~\eqref{eq:Q_cosmography} for $\omega_{d}=-1.1,-1,-0.9,-0.8$. For constant $\omega_{d}\neq-1$, $Q\neq0$ even for $\Lambda$CDM kinematics: with the reconstructed $q_{0}$ and $j_{0}$ of the four unbinned SN compilations, a quintessence-like intrinsic equation of state, $\omega_{d}=-0.9$ ($-0.8$), requires $Q_{0}/H_{0}^{3}\simeq-0.4$ to $-0.7$ ($-1.25$ to $-1.6$), i.e. energy flowing from dark matter to dark energy, while a phantom $\omega_{d}=-1.1$ requires $Q_{0}/H_{0}^{3}\simeq+0.6$ to $+0.8$. The data constrain the combination $2j-6q(1+\omega_{d})+1+3\omega_{d}$ and not the coupling and the equation of state separately, in agreement with the GP reconstructions of Refs.~\cite{YangGuoCai2015,Bonilla2022}, which find no evidence for interaction when $\omega_{d}=-1$ and an apparent one when $\omega_{d}$ departs from $-1$. As discussed in Sec.~\ref{sec:general_w}, choosing instead $\omega_{d}(z)=\omega_{D}^{\rm rec}(z)$ returns $Q\equiv0$ identically.

As an example of a genuinely dynamical intrinsic equation of state, we consider the CPL form $\omega_{d}(z)=w_{0}+w_{a}z/(1+z)$, for which $\omega_{d}'=w_{a}/(1+z)^{2}$, and insert it, together with the reconstructed $H$, $H'$ and $H''$, in Eq.~\eqref{eq:Q_general_wz}. For definiteness we take the central values of the $w_{0}w_{a}$CDM fits above, $(w_{0},w_{a})=(-0.885,-0.229)$ for Pantheon+ and CC+DESI DR2, and $(-0.843,-0.567)$ for DES-Dovekie. This is an illustrative choice: those values describe a non-interacting background, and here they are used as the intrinsic equation of state of the interacting model, which the background data alone cannot determine. The result is included in Fig.~\ref{fig:Qw}. Since $\omega_{d}(0)>-1$, the coupling is negative at low redshift, $Q_{0}/H_{0}^{3}=-1.14^{+0.46}_{-1.20}$ (Pantheon+), $-2.71^{+0.49}_{-0.67}$ (DES-Dovekie) and $-0.76^{+1.15}_{-0.94}$ (CC+DESI DR2), i.e. an energy flow from dark matter to dark energy, and $Q=0$ is excluded at $95\%$ confidence for $z\lesssim0.13$ with Pantheon+ and for $z\lesssim0.21$ and $0.43\lesssim z\lesssim0.57$ with DES-Dovekie, while it remains allowed over the whole trusted range with CC+DESI DR2. As for constant $\omega_{d}$, this is a statement about the pair $(\omega_{d},Q)$ and not about $Q$ alone: the same expansion history is described without interaction by $\omega_{D}^{\rm rec}$, and with a coupling compatible with zero by $\omega_{d}=-1$.

Before moving on, the comparison with the cosmographic analysis of Ref.~\cite{Luongo2014} becomes straightforward: their third-order fit of Union2.1 gives $j_{0}=0.979^{+0.531}_{-0.563}$, fully consistent with our non-parametric reconstruction of the same compilation and of the updated ones, which is considerably more precise. Through Eq.~\eqref{eq:Cp_equals_Q}, both analyses agree that $C_{p0}$, and hence $Q_{0}$, is compatible with zero.

Thermodynamically, a sign change of $Q$ is a much stronger statement than a change in its magnitude. As discussed in Sec. \ref{sec:second_law}, it requires the temperatures of the two dark components to cross. Equivalently, in the language of Sec. \ref{sec:specific_heats}, the term $\omega_{d}Q/[(1+z)H]$ in Eq. \eqref{eq:Cp} changes sign at the same redshift, so $C_{p}$ inherits the transition instantaneously, while $C_{V}$, which depends on $Q$ only through the integral in Eq. \eqref{eq:rho_d_int}, responds with \emph{a delay}. Similar sign changing behavior of $Q$, and the associated phase transitions in the dark sector were analyzed from a holographic perspective in \cite{Lepe2016}, where it was shown that such crossings are admissible but come at the price of changes in the sign of the heat capacities. Our reconstructions do not require such a crossing. The medians do change sign, from slightly positive values at $z\simeq0$ to negative values at intermediate redshift (at $z\lesssim0.3$ for the SN compilations and around $z\simeq0.8$ for CC+DESI DR2), but within the trusted ranges $Q=0$ lies within the $95\%$ band for every data set except DES-SN5YR, whose departure is not confirmed by the recalibrated DES-Dovekie sample. A dark sector whose temperatures $T_{m}$ and $T_{d}$ never cross is therefore fully compatible with the data.

\subsection{Thermodynamic stability and heat capacities}
\label{sec:res_stability}

\begin{figure*}[htb]
\includegraphics[width=0.9\textwidth]{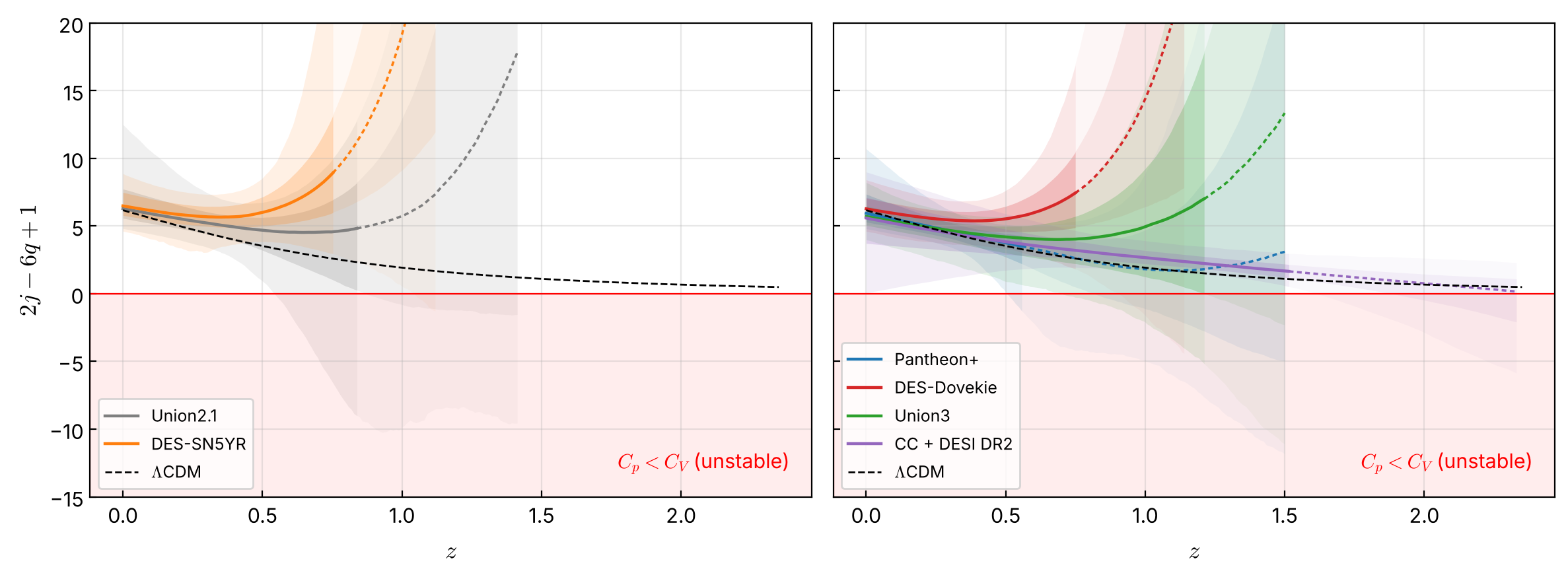}
\caption{Stability combination $2j-6q+1$, which has the sign of $C_{p}-C_{V}$ [Eq.~\eqref{eq:stability_cosmo}], with $68\%$ and $95\%$ bands (marginalized); left: Union2.1 and DES-SN5YR, right: Pantheon+, DES-Dovekie, Union3 and CC+DESI DR2. The shaded region corresponds to $C_{p}<C_{V}$. The black dashed line is $\Lambda$CDM, for which $2j-6q+1=3-6q\to0$ in the matter era. Solid lines and darker bands: trusted range $z\le z_{90}$; dashed lines and lighter bands: $z>z_{90}$ (Sec.~\ref{sec:gp_method}).}
\label{fig:stability}
\end{figure*}

Figure~\ref{fig:stability} shows the stability combination $2j-6q+1$, which by Eq.~\eqref{eq:stability_cosmo} has the sign of $C_{p}-C_{V}$ for $T'>0$. At the present epoch, $2j_{0}-6q_{0}+1=6.29^{+1.45}_{-0.71}$ (Union2.1), $6.49^{+0.99}_{-0.70}$ (DES-SN5YR), $5.94^{+1.42}_{-0.64}$ (Pantheon+), $6.27^{+0.79}_{-0.62}$ (DES-Dovekie), $5.70^{+0.78}_{-0.65}$ (Union3), and $5.59^{+1.52}_{-1.87}$ (CC+DESI DR2), all consistent with the $\Lambda$CDM value $\simeq6.2$ and far from the marginal regime. Within the trusted ranges, $C_{p}-C_{V}>0$ is established at $95\%$ confidence, i.e. the $2.3$ percentile of $2j-6q+1$ is positive, for all $z\le z_{90}$ with DES-SN5YR, DES-Dovekie and CC+DESI DR2, and from $z=0$ up to $z\simeq0.54$ (Union2.1), $0.50$ (Pantheon+) and $0.70$ (Union3); at $68\%$ confidence it holds practically over the whole trusted range of every compilation. With the narrower ML-II bands the $95\%$ region covers the whole trusted range except for Union2.1 ($z\le0.74$) and Union3 ($z\le0.85$). Beyond these redshifts the lower edge of the band crosses zero, as expected from the shrinking $\Lambda$CDM margin discussed in Sec.~\ref{sec:stability} and from the growing uncertainty; the median of the marginalized reconstructions remains positive everywhere and no compilation favors $C_{p}<C_{V}$. Equivalently, the bound \eqref{eq:Q_stability_bound} on a positive coupling, $Q<H^{3}(3-6q)$, is satisfied with a wide margin over the trusted ranges.

\begin{figure*}[htb]
\includegraphics[width=\textwidth]{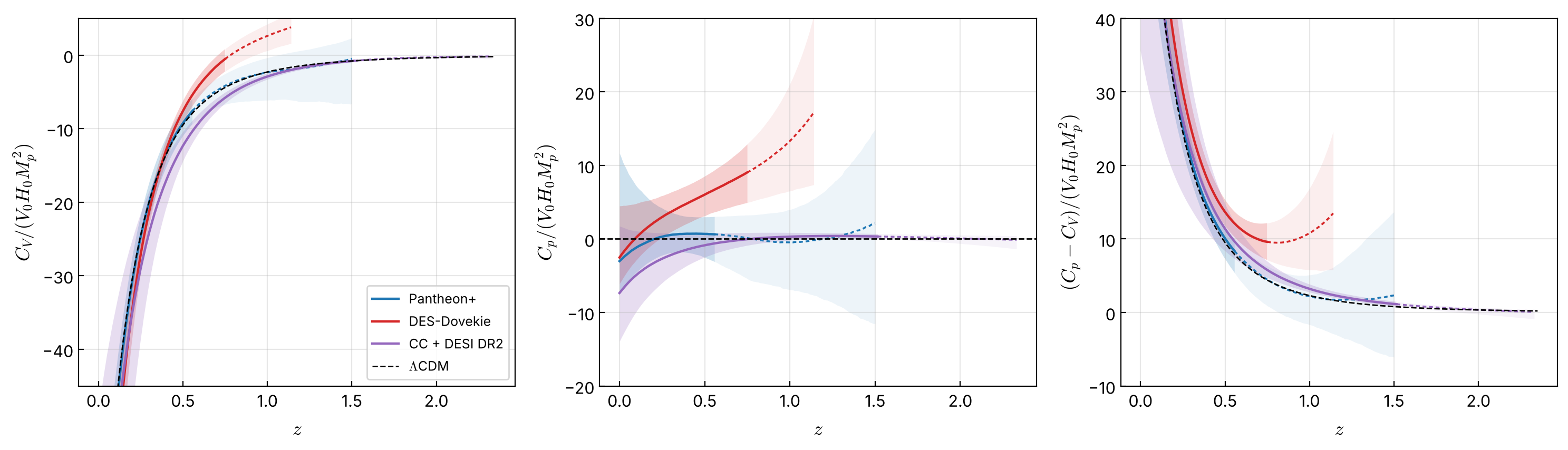}
\caption{Heat capacities at constant volume and pressure, and their difference, assuming the apparent-horizon temperature $T_{h}=H/2\pi$ [Eq.~\eqref{eq:C_horizon}], in units of $V_{0}H_{0}M_{p}^{2}$, for Pantheon+, DES-Dovekie and CC+DESI DR2 ($68\%$ bands, marginalized). Black dashed lines: $\Lambda$CDM. Solid lines and darker bands: trusted range $z\le z_{90}$; dashed lines and lighter bands: $z>z_{90}$ (Sec.~\ref{sec:gp_method}).}
\label{fig:heat}
\end{figure*}

Figure~\ref{fig:heat} shows the heat capacities \eqref{eq:C_horizon} obtained under the assumption that the cosmic fluid shares the temperature of the apparent horizon. The required condition $T_{h}'>0$, i.e. $q>-1$, is satisfied over the whole trusted range by more than $99\%$ of the posterior samples of every compilation. $C_{V}$ is negative wherever $q<1/2$, the familiar signature of a self-gravitating accelerating configuration, and $C_{p}$ is compatible with zero at low redshift, in agreement with $Q_{0}\simeq0$. The reduced capacities \eqref{eq:reduced_c} carry the same information without any assumption on $T(z)$.
\section{Comparison with previous kernel reconstructions}
\label{sec:comparison}

Model independent reconstructions of the dark-sector coupling have been attempted before. Cai and
Su \cite{Cai2010} and Salvatelli \emph{et al.} \cite{Salvatelli2014} used redshift bins, Solano and
Nucamendi \cite{Solano2012} employed Chebyshev polynomials, and several authors have applied GP to interacting scenarios \cite{Bonilla2021,YangGuoCai2015,Mukherjee2021,Bonilla2022}. The most complete study of this kind, and the
natural benchmark for the present work, is that of Escamilla \emph{et al.} \cite{Escamilla2023}, who reconstructed the interaction kernel with both a binning scheme and a GP interpolation. Since that work addresses the same physical question as ours, it is worth setting out the differences carefully.

Before doing so, we place our results in the context of the other model-independent reconstructions. Yang, Guo and Cai \cite{YangGuoCai2015} were the first to reconstruct the coupling with GP directly from the Union2.1 supernovae after specifying the dark-energy equation of state; they found the interaction consistent with zero for $\omega_{d}=-1$, for constant $\omega_{d}$ between $-1.1$ and $-0.9$ and for the CPL parametrization, and an apparent interaction at $95\%$ confidence only when $\omega_{d}$ departs clearly from $-1$, a manifestation of the degeneracy discussed in Sec.~\ref{sec:res_Q}. Our reconstruction of the same compilation agrees with their conclusion. Mukherjee and Banerjee \cite{Mukherjee2021}, using GP with cosmic chronometers, Pantheon and BAO, found the absence of interaction plausible, with a non-significant present-day coupling directed from dark energy to dark matter, consistent with thermodynamic requirements; this is also the sign of our central values of $Q_{0}$. Von Marttens \emph{et al.} \cite{vonMarttens2021} found $\Lambda$CDM consistent at least at $3\sigma$ over the whole redshift range with SNe, CC and BAO, and Bonilla \emph{et al.} \cite{Bonilla2022} found a late-time preference for an interaction when $\omega_{d}=-1$ that disappears when the equation of state is left free. Wang \emph{et al.} \cite{Wang2015} reconstructed a dark matter--vacuum coupling non-parametrically from CMB, SN and large-scale-structure data, finding that it eases tensions between data sets without being preferred by the Bayesian evidence; reconstructions with other data or forecasts include Refs.~\cite{Yang2019rec,CaiTamaniniYang2017}, and the reconstruction of the interaction rate in holographic models goes back to Ref.~\cite{SenPavon2008}. The DESI data have motivated a new generation of analyses. Li and Zhang \cite{LiZhang2025} reconstructed the coupling in twenty redshift bins with a smoothness prior from DESI DR2, CMB and three SN samples, and found a sign reversal, with energy flowing from dark matter to dark energy at early times and in the opposite direction later, the low-redshift behavior depending on the SN sample; Guedezounme, Dinda and Maartens \cite{Guedezounme2026} found a non-zero coupling at more than $3\sigma$ around $z\simeq0.3$, with the same pattern of energy flow, when the dark energy is required to be intrinsically non-phantom; Yang \emph{et al.} \cite{Yang2026beyond} found a small negative coupling at more than $2\sigma$ for constant $w$, which weakens for a dynamical dark energy, with the Bayesian comparison still favoring $\Lambda$CDM; and Li \emph{et al.} \cite{intH03} report a preference for dark-sector interactions with current data. These analyses combine BAO and the CMB with SNe and, in most cases, adopt a specific form of the coupling; the purely kinematic, background-only reconstruction presented here is complementary to them, and its uncertainties provide a model-independent benchmark that any detected coupling must respect at low redshift.

Reference \cite{Escamilla2023} treats the kernel as an \emph{input}: the dimensionless coupling $\Pi_{\rm DE}=-Q/(3H\rho_{c,0})$ is described by five free amplitudes at fixed nodes in $0\le z\le3$, joined either by hyperbolic tangents or by a GP interpolation, the
continuity equations are integrated forward, and the amplitudes are constrained by nested sampling. Our approach inverts the field equations so that $Q$ is an \emph{output} given by
Eq. \eqref{eq:Q_general_wz}. The consequences are substantial. We introduce no nodes, no smoothness parameter, no priors on the kernel amplitudes, and, crucially, no additional free parameters; features in $Q(z)$ are inherited from the data through $H''$ rather than being resolved at a resolution fixed by the binning. The price is symmetric: because we add no parameters, we also cannot perform Bayesian model selection against $\Lambda$CDM. Reference \cite{Escamilla2023} can, and finds that although the reconstructions improve the fit substantially ($-2\Delta\ln\mathcal{L}_{\max}$ up to $\simeq8.6$), the Bayesian evidence penalizes the extra degrees of freedom ($\ln B\simeq-3.9$). Our reconstruction sidesteps this penalty by construction at the cost of not producing an evidence statement at all. The two methods are therefore complementary rather than competing.

Additionally, in \cite{Escamilla2023} the GP acts as an interpolator between free node amplitudes inside the likelihood. In our case the GP is the actual non-parametric
regression on the data, and we exploit a property that a mere interpolator does not need: the fact
that derivatives of a GP are GPs with analytically known covariances. It is this property that makes the algebraic inversion of the field equations possible, and it is the reason our reconstruction requires $D'''$ but no forward integration. Furthermore, the aforementioned work combines cosmic chronometers, Pantheon+ and BAO with a BBN calibration of the sound horizon, reaching $z\simeq3$ and including a baryon component with its own prior. Our SN reconstructions are controlled by the data only up to $z_{90}\simeq0.6$--$1.2$ (Table~\ref{tab:data}) but are free of external calibration and of assumptions about the baryon sector; the CC+DESI DR2 reconstruction reaches $z\simeq2.3$, with a trusted range $z\le1.53$, at the price of the $r_{d}$ calibration. 

Reference \cite{Escamilla2023} motivates its priors on $\Pi_{\rm DE}$ from structure formation, requiring $|\Pi_{\rm DE}|\lesssim\Omega_{m}H^{2}/H_{0}^{2}$
 to keep $\omega_{\rm eff,DM}$ near zero and not spoil galaxy formation. This is a sound but purely phenomenological criterion, and it constrains only the amplitude. Our thermodynamic framework (Sec.~\ref{sec:thermo}) supplies criteria of a different nature: the second law constrains the \emph{sign} of $Q$ through the temperature hierarchy of the dark sector, and the positivity of $C_{p}-C_{V}$ constrains its \emph{amplitude} pointwise in redshift through
Eq. \eqref{eq:Cp_minus_CV}. In our analysis, neither condition is enforced as a prior—the reconstruction remains fully unconstrained—but both serve as physical benchmarks against which the outcome can be evaluated.

The sign of the energy transfer deserves a careful comparison. Reference \cite{Escamilla2023} reports, at the $1\sigma$ level, oscillatory features in $\Pi_{\rm DE}(z)$ and the possibility of a change in the sign of the energy transfer, consistent with the earlier binned reconstruction of \cite{Cai2010} and with sign-switching interaction models \cite{Pan2019sign}, which would place a transition near the onset of acceleration; a similar pattern has been found with DESI DR2 \cite{LiZhang2025,Guedezounme2026}. In our framework a sign change is simply a crossing of $j=1$. The medians of our reconstructions do cross $j=1$, from slightly positive $Q$ at $z\simeq0$ to negative $Q$ at intermediate redshift (around $z\simeq0.8$ for CC+DESI DR2), which is qualitatively the same pattern; however, within the trusted ranges $Q=0$ remains within the $95\%$ band except for DES-SN5YR, and the departure seen in that sample is not confirmed by its recalibration (DES-Dovekie), by Pantheon+, by Union3 or by CC+DESI DR2. We therefore regard the present background data, used non-parametrically, as consistent with $Q=0$; a sign change is neither required nor excluded.

The analyses, however, diverge in their implications for the behavior of dark energy. In particular, Ref. \cite{Escamilla2023} reports the presence of a pole in the effective equation of state at approximately $z\simeq2.3$, the characteristic signature of a dark energy density that changes sign, becoming negative at early times. In our formulation, $\rho_{d}$ is fixed algebraically by Eq. \eqref{eq:rho_d_H}, so its sign is controlled by $2(1+z)HH'-3H^{2}$ and no pole in $\omega_{D}$ is required to accommodate a sign change; the question becomes a direct one about the reconstructed expansion history. With CC+DESI DR2 our reconstruction reaches $z\simeq2.3$. For $\omega_{d}=-1$, Eq.~\eqref{eq:rho_d_H} gives $\rho_{d}=H^{2}(1-2q)$, so that $\rho_{d}<0$ requires $q>1/2$. At the end of the trusted range we find $q(z=1.53)=0.31^{+0.04}_{-0.03}$, i.e. $\rho_{d}>0$ with probability above $0.99$; at $z=2.33$, beyond the trusted range, the reconstruction gives $q=0.42^{+0.09}_{-0.13}$, i.e. $\rho_{d}>0$ with probability $0.79$ ($0.84$ for ML-II). The data therefore do not support, although they cannot exclude, a change of sign of the dark-energy density near $z\simeq2.3$.

\section{Conclusions}\label{sec:conclusions}

We have outlined a method to reconstruct the interaction term between dark matter and dark energy that does not rely on any prior assumption about its functional form. By inverting the background field equations of a two-fluid dark sector, we obtained $Q$ as an explicit algebraic functional of the expansion history, Eq. \eqref{eq:Q_general_wz}, and in cosmographic language as a
function of the jerk and deceleration parameters alone, Eq. \eqref{eq:Q_cosmography}. For a
cosmological constant-like equation of state, this collapses to the following simple statement
$Q=2H^{3}(1-j)$: the dark-sector coupling is measured by the departure of the jerk parameter from unity.

This kinematic identity has a thermodynamic counterpart that we regard as the conceptual center of the paper. Comparing with the cosmographic construction of the specific heats of the universe within the standard scenario \cite{Luongo2014}, we found $C_{p}=-VQ/[T'(1+z)H]$: the interaction term and the specific heat at constant pressure are the same observable, up to a positive kinematic factor. A vanishing coupling, a vanishing $C_{p}$ and $j=1$ are three ways of saying the same thing, and the positivity of $C_{p}-C_{V}$ becomes the model independent stability criterion $2j(z)-6q(z)+1>0$, equivalently $Q<H^{3}(3-6q)$. Thermodynamics thus constrains not only the direction of the energy flow, through the second law, but also its magnitude, through a quantity that any reconstruction of the expansion history already provides.

Applying the method to five SN Ia compilations (Union2.1, DES-SN5YR, Pantheon+, Union3 and DES-Dovekie) through a GP reconstruction of the normalized comoving distance and its derivatives, and to cosmic chronometers combined with DESI DR2 BAO through a GP reconstruction of $H(z)$, we find a present jerk parameter consistent with unity in all cases, $j_{0}\simeq0.7$--$1.0$ with uncertainties of $0.2$--$0.5$, and therefore a present coupling $Q_{0}$ consistent with zero. The central values lean towards a mild energy transfer from dark energy to dark matter, the direction favored by the second law when the dark energy is the hotter component and the one that alleviates the coincidence problem, but not significantly. The stability combination is $2j_{0}-6q_{0}+1\simeq6$, as in $\Lambda$CDM, and $C_{p}>C_{V}$ is established at $95\%$ confidence from $z=0$ up to $z\simeq0.5$--$0.7$ or over the whole trusted range, depending on the data set; beyond it the stability margin shrinks, as it does in $\Lambda$CDM during matter domination. Assuming that the cosmic fluid shares the apparent-horizon temperature, $T'>0$ is satisfied within the trusted ranges, $C_{V}<0$ wherever the expansion is not too strongly decelerated, and $C_{p}$ is compatible with zero today. At intermediate and high redshift the medians of the reconstructions show $j>1$, i.e. $Q<0$, and hence an apparent change of sign of the coupling, from slightly positive values today to negative values in the past, qualitatively similar to the pattern found in recent DESI-based analyses \cite{LiZhang2025,Guedezounme2026}; however, within the range where each reconstruction is controlled by the data ($z\le z_{90}$), $Q=0$ remains within the $95\%$ bands for every data set except DES-SN5YR, whose departure at $0.45\lesssim z\le0.75$ occurs in the upper part of its trusted range and is not confirmed by the recalibrated DES-Dovekie sample, nor by Pantheon+, Union3 or CC+DESI DR2.

A methodological lesson deserves emphasis. The third derivative of a GP reconstruction, and hence $j$ and $Q$, is very sensitive to the GP hyperparameters, whose marginal likelihood is remarkably flat. Fixing them at the maximum, as is customary, neglects the dominant source of uncertainty: marginalizing over them broadens the interval of $j_{0}$ by up to a factor of $\sim2$ and removes the $95\%$ exclusion of $j=1$ that the fixed-hyperparameter reconstruction of DES-Dovekie shows at intermediate redshift. Features in $j(z)$ or $Q(z)$ should therefore be assessed only after this uncertainty has been propagated, in line with the warning of Ref.~\cite{DiValentinoMena2020} about spurious detections of a coupling. A second lesson concerns the redshift range: near the upper edge of a sample a zero-mean GP relaxes towards its prior, which pushes $q$ and $j$ upwards, and a single isolated point can decide between nearly degenerate maxima of the marginal likelihood, as the SN at $z=2.26$ does for Pantheon+. Restricting the interpretation to the range where most of the data lie, $z\le z_{90}$, removes the most extreme of these effects without discarding any data. The same remark applies to the cosmographic comparison: our reconstructed $j_{0}$ agrees with the third-order cosmographic value $j_{0}=0.98\pm0.55$ of Ref.~\cite{Luongo2014} from Union2.1, and through $C_{p}=-VQ/[T'(1+z)H]$ both analyses find $C_{p0}$ compatible with zero.

The dark degeneracy, which is explicit in our formulation, sets the limits of any background-only reconstruction. The intrinsic equation of state cannot be inferred from the expansion history: inserting the reconstructed $\omega_{D}^{\rm rec}$ in the reconstruction formula gives $Q\equiv0$ identically, while a constant $\omega_{d}\neq-1$ requires $Q\neq0$ even for $\Lambda$CDM kinematics, with energy flowing from dark matter to dark energy for $\omega_{d}>-1$ and in the opposite direction for $\omega_{d}<-1$; likewise, an intrinsic CPL equation of state with the $(w_{0},w_{a})$ values preferred by DESI DR2 and SNe requires $Q<0$ at low redshift. Conversely, the $w$CDM fit to DESI DR2 BAO and Pantheon+ obtained with \texttt{Cobaya}, $w=-0.92\pm0.04$, is equivalent to a vacuum energy decaying into dark matter with $Q_{0}/H_{0}^{3}=0.50^{+0.21}_{-0.24}$, which lies within our non-parametric bounds.

In contrast to the Bayesian kernel reconstructions in the literature \cite{Escamilla2023}, our approach does not rely on any free parameters and thus avoids any evidence penalty; for the same reason, it also does not provide a basis for model selection; it is limited to $z\lesssim0.6$--$1.2$, the trusted ranges of the supernova samples, whereas binned Bayesian reconstructions reach $z\simeq3$; and it requires three numerical derivatives of the data, which is the dominant source of uncertainty at high-redshift. Taken together with the parametric and binned reconstructions that combine BAO, CMB and SNe \cite{Escamilla2023,LiZhang2025,Guedezounme2026,Yang2026beyond}, our results indicate that, at the background level and with present data, a sign change of the coupling near the onset of acceleration is allowed but not required.

Some straightforward extensions of this framework can be imagined. One option is to perform the analysis in a spatially curved background, in which case the reconstruction formulae gain an explicit $k(1+z)^{2}$ term. This additional contribution has been shown to reduce the estimated error in cosmological reconstructions carried out using GP \cite{curv}. We have taken a first step towards incorporating cosmic chronometer and BAO observations, which extend the redshift range to $z\simeq2.3$. A joint GP of SN distances and BAO, with the relative calibration $H_{0}r_{d}$ treated as a hyperparameter, together with the forthcoming DESI data releases, will allow a test of the high-$z$ behavior of the reconstruction in comparison with \cite{Escamilla2023}. Finally, prior mean functions and kernels other than the squared exponential deserve to be explored.

\begin{acknowledgments}
G. A. P., A. A. A. L. and M. C. work was partially supported by S.N.I.I. (SECIHTI-M\'exico). G. A. P. was supported by SECIHTI through the {\it Estancias Posdoctorales por México 2023(1)} program. IGD and AAL acknowledge VIEP-BUAP for supporting this work by means of the "Proyectos VIEP 2026" program with I.D. 00844-PV/2026.
\end{acknowledgments}

\appendix
\section{Explicit derivation of the reconstruction formula}\label{app:derivation}

We collect here the differentiation leading to Eq. \eqref{eq:Q_general_wz}. Writing
Eq. \eqref{eq:rho_m_H} in terms of $Y=H^{2}$, which is included solely to simplify the notation,
\begin{equation}
\rho_{m}(z)=\frac{3\big[1+\omega_{d}(z)\big]Y-(1+z)Y'}{\omega_{d}(z)},
\end{equation}
and inserting it into the master relation \eqref{eq:Q_general},
\begin{equation}
\frac{Q(z)}{H(z)}=3\rho_{m}-(1+z)\frac{d\rho_{m}}{dz},
\end{equation}
a direct computation gives
\begin{widetext}
\begin{equation}
\frac{Q\,\omega_{d}^{2}}{H}=
(1+z)^{2}\omega_{d}Y''
-(1+z)\omega_{d}(3\omega_{d}+5)Y'
+9\omega_{d}(\omega_{d}+1)Y
+\omega_{d}'\Big[3(1+z)Y-(1+z)^{2}Y'\Big],
\end{equation}
\end{widetext}
which is Eq. \eqref{eq:Q_general_wz}. For the cosmographic form, we use $\dot f=-(1+z)Hf'$ for any function of redshift, together with
$\dot H=-H^{2}(1+q)$ and $\ddot H=H^{3}(j+3q+2)$. These give
\begin{align}
(1+z)Y'&=2H^{2}(1+q),\\
(1+z)^{2}Y''&=2H^{2}\big(j+2q+1\big).
\end{align}
Substituting into Eq. \eqref{eq:Q_final} for constant $\omega_{d}$ yields, after collecting terms,
\begin{equation}
Q=\frac{H^{3}}{\omega_{d}}\Big[2j-6q(1+\omega_{d})+(1+3\omega_{d})\Big],
\end{equation}
which is Eq.~\eqref{eq:Q_cosmography}.

\section{Parameter state and degeneracy condition}\label{app:omega}
This appendix expands on Eqs. \eqref{var2} and \eqref{eq:wDrec_split} and clarifies some important points: the reconstructed equation of state $\omega_{D}^{\rm rec}$ does not require the physical matter to scale as $(1+z)^3$. It is a relabeling of the dark sector that makes the dark degeneracy \cite{Kunz2009,vonMarttens2019} explicit. In Kunz's original argument, the interacting and non-interacting descriptions are strictly indistinguishable at the background level. Because the Einstein equations couple only to the total energy-momentum tensor, the split of the dark sector is not an observable. The same $H(z)$ is reproduced by:
\begin{itemize}
\item Description A (interacting). Matter $\rho_{m}$ that does not scale as $(1+z)^3$ (since $Q\neq0$) and dark energy with intrinsic $\omega_{d}$, coupled by $Q$; this is the physical model reconstructed in the main text through Eqs. \eqref{eq:rho_d_H}-\eqref{eq:Q_final}. It never assumes $\rho_{m}\propto(1+z)^3$.
\item Description B (reconstructed). Standard matter $\rho_{m}^{\rm rec}=\rho_{m,0}(1+z)^3$ and a dark energy $\rho_{D}^{\rm rec}=\rho_{d}+\delta\rho_{m}$ with a dynamical effective equation of state $\omega_{D}^{\rm rec}(z)$ and no interaction. The assumption $\rho_{m}^{\rm rec}\propto(1+z)^3$ is the definition of this description, not a claim about the physical matter.
\end{itemize}
\subsection{Derivation of Eq. \eqref{var2}}
Both Friedmann equations involve only totals. From Eq. \eqref{eq:friedmann1}, $\rho_{t}\equiv\rho_{m}+\rho_{d}=3H^2$, while Eq. \eqref{eq:friedmann2}, written as $\dot H=-\tfrac12(\rho_{t}+p_{t})$ with $p_{t}=\omega_{d}\rho_{d}$ since $p_{m}=0$, gives
\begin{equation}
p_{t}=-2\dot H-3H^2=(1+z)\big(H^{2}\big)'-3H^{2}, 
\label{eq:app_pt}
\end{equation}
where we used $\dot H=-(1+z)HH'$ and $2HH'=(H^2)'$. Imposing minimal coupling ($Q=0$) in the matter continuity equation \eqref{eq:cont_m} fixes the reconstructed matter density,
\begin{equation}
\rho_{m}^{\rm rec}(z)=\rho_{m,0}(1+z)^3=3H_0^2\,\Omega_{dm,0}(1+z)^3, 
\label{eq:app_rhomrec}
\end{equation}
so that the reconstructed dark-energy density is $\rho_{D}^{\rm rec}=\rho_{t}-\rho_{m}^{\rm rec}=3[H^2-\Omega_{dm,0}H_0^2(1+z)^3]$. Because matter has no pressure, the observer attributes the entire pressure to dark energy, $\omega_{D}^{\rm rec}\equiv p_{t}/\rho_{D}^{\rm rec}$, as given in Eq. \eqref{var2}. The single non-trivial input is Eq. \eqref{eq:app_rhomrec}: $\Omega_{dm,0}$ enters only here.
Description B is an internally consistent non-interacting model. First, it preserves the totals, hence $H(z)$:
\begin{equation}
\rho_{m}^{\rm rec}+\rho_{D}^{\rm rec}=\rho_{t},\qquad
\omega_{D}^{\rm rec}\rho_{D}^{\rm rec}=p_{t}. 
\end{equation}
Second, its dark energy is separately conserved. Subtracting the reconstructed matter continuity $\dot\rho_{m}^{\rm rec}+3H\rho_{m}^{\rm rec}=0$ from the exact total conservation $\dot\rho_{t}+3H(\rho_{t}+p_{t})=0$ (the sum of Eqs.~\eqref{eq:cont_m} and \eqref{eq:cont_d}), and using $p_{t}=\omega_{D}^{\rm rec}\rho_{D}^{\rm rec}$, yields
\begin{equation}
\dot\rho_{D}^{\rm rec}+3H\big(1+\omega_{D}^{\rm rec}\big)\rho_{D}^{\rm rec}=0 . 
\label{eq:app_cont_rec}
\end{equation}
Thus the non-standard part of the matter, $\delta\rho_{m}=\rho_{m}-\rho_{m,0}(1+z)^3$ (generated by $Q$ in Description A), is reassigned to the dark energy in Description B, and the reconstructed dark sector obeys a source-free continuity equation with a dynamical $\omega_{D}^{\rm rec}$. No inconsistency arises because $\rho_{m}\propto(1+z)^3$ is imposed only on the {\it relabeled} matter, not on the physical one.
\subsection{The degeneracy between Eqs. \eqref{var2} and \eqref{eq:wDrec_split}}
Using Eq. \eqref{eq:rho_d_H}, the intrinsic dark-energy density satisfies $\omega_{d}\rho_{d}=2(1+z)HH'-3H^2=p_{t}$. Substituting $p_{t}=\omega_{d}\rho_{d}$ and $\rho_{D}^{\rm rec}=\rho_{d}+\delta\rho_{m}$ into $\omega_{D}^{\rm rec}=p_{t}/\rho_{D}^{\rm rec}$ gives Eq. \eqref{eq:wDrec_split},
\begin{equation}
\omega_{D}^{\rm rec}(z)=\frac{\omega_{d}\rho_{d}}{\rho_{d}+\delta\rho_{m}} . 
\end{equation}
Equations \eqref{var2} and \eqref{eq:wDrec_split} are therefore the same function written from opposite ends: Eq. \eqref{var2} in terms of the observable expansion history and the assumed $\Omega_{dm,0}$, and Eq. \eqref{eq:wDrec_split} in terms of the interacting-model quantities $(\omega_{d},Q)$, since $\delta\rho_{m}=-(1+z)^3\!\int_0^z Q(z')\,[H(z')(1+z')^4]^{-1}dz'$. Two consequences follow. (i) $\omega_{D}^{\rm rec}$ is independent of $\omega_{d}$. Hence, a whole family of interacting models $(\omega_{d},Q)$ reproduces the same $\omega_{D}^{\rm rec}(z)$ and the same $H(z)$. (ii) At fixed $H(z)$, Eq. \eqref{var2} still depends on $\Omega_{dm,0}$, so the background does not determine $\Omega_{dm,0}$; it must be assumed. This is precisely the dark degeneracy of Ref. \cite{Kunz2009}: interacting dark energy is always equivalent to a family of non-interacting models, and $\Omega_{m}$ is not measurable from the expansion history alone. Consequently, $\omega_{D}^{\rm rec}$ is used here only to exhibit the degeneracy and plays no role in the reconstruction of $Q$, which fixes $\omega_{d}$ and proceeds algebraically through $\rho_{m}$.


\begin{thebibliography}{99}
\bibitem{Riess1998} A.~G.~Riess \emph{et al.} [Supernova Search Team],
Astron.\ J.\ \textbf{116}, 1009 (1998).

\bibitem{Perlmutter1999} S.~Perlmutter \emph{et al.} [Supernova Cosmology Project],
Astrophys.\ J.\ \textbf{517}, 565 (1999).

\bibitem{Weinberg1989} S.~Weinberg,
Rev.\ Mod.\ Phys.\ \textbf{61}, 1 (1989).

\bibitem{Zlatev1999} I.~Zlatev, L.~M.~Wang and P.~J.~Steinhardt,
Phys.\ Rev.\ Lett.\ \textbf{82}, 896 (1999).

\bibitem{Riess2022} A.~G.~Riess \emph{et al.},
Astrophys.\ J.\ Lett.\ \textbf{934}, L7 (2022).

\bibitem{DiValentino2021} E.~Di Valentino \emph{et al.},
Class.\ Quant.\ Grav.\ \textbf{38}, 153001 (2021).

\bibitem{DiValentinobook} E.~Di Valentino and D.~Brout, \emph{The Hubble Constant Tension}, Springer Series in Astrophysics and Cosmology, (2024).

\bibitem{Abdalla2022} E.~Abdalla \emph{et al.},
JHEAp \textbf{34}, 49 (2022).

\bibitem{DESI2025} DESI Collaboration, Phys.\ Rev.\ D {\bf 112}, 083515 (2025).

\bibitem{Amendola2000} L.~Amendola,
Phys.\ Rev.\ D \textbf{62}, 043511 (2000).

\bibitem{WangReview2016} B.~Wang, E.~Abdalla, F.~Atrio-Barandela and D.~Pav\'on,
Rept.\ Prog.\ Phys.\ \textbf{79}, 096901 (2016).

\bibitem{WangReview2024} B.~Wang, E.~Abdalla, F.~Atrio-Barandela and D.~Pav\'on,  Rep.\ Prog.\ Phys. {\bf 87}, 036901 (2024).

\bibitem{Bolotin2015} Y.~L.~Bolotin, A.~Kostenko, O.~A.~Lemets and D.~A.~Yerokhin,
Int.\ J.\ Mod.\ Phys.\ D \textbf{24}, 1530007 (2015).

\bibitem{Aguilar2022} G.~Aguilar-P\'erez, A.~A.~Avilez-L\'opez and M.~Cruz, JCAP {\bf 11}, 016 (2022).

\bibitem{van_der_Westhuizen_2025} M.~van~der~Westhuizen, A.~Abebe and E.~Di~Valentino, Phys.\ Dark\ Univ. {\bf 50}, 102119 (2025).

\bibitem{van_der_Westhuizen_20252} M.~van~der~Westhuizen, A.~Abebe and E.~Di~Valentino, Phys.\ Dark\ Univ. {\bf 50}, 102120 (2025).

\bibitem{intH01} E.~Di~Valentino, A.~Melchiorri and O.~Mena, Phys.\ Rev.\ D {\bf 96},  043503 (2017).

\bibitem{intH02} E.~Di~Valentino, A.~Melchiorri, O.~Mena and S.~Vagnozzi, Phys.\ Dark\ Univ. {\bf 30}, 100666 (2020).

\bibitem{intH03} Tian-Nuo~Li, W.~Giare, Guo-Hong~Du, Yun-He~Li, E.~Di~Valentino, Jing-Fei~Zhang and Xin~Zhang, arXiv:2601.07361 [astro-ph.CO]

\bibitem{ZimdahlPavon2001} W.~Zimdahl and D.~Pav\'on, Phys.\ Lett.\ B \textbf{521}, 133 (2001).

\bibitem{Chimento2003} L.~P.~Chimento, A.~S.~Jakubi, D.~Pav\'on and W.~Zimdahl, Phys.\ Rev.\ D \textbf{67}, 083513 (2003).

\bibitem{delCampo2009} S.~del~Campo, R.~Herrera and D.~Pav\'on, JCAP \textbf{01}, 020 (2009).

\bibitem{Yang2018tale} W.~Yang, S.~Pan, E.~Di~Valentino, R.~C.~Nunes, S.~Vagnozzi and D.~F.~Mota, JCAP \textbf{09}, 019 (2018).

\bibitem{Pan2019dyn} S.~Pan, W.~Yang, E.~Di~Valentino, E.~N.~Saridakis and S.~Chakraborty, Phys.\ Rev.\ D \textbf{100}, 103520 (2019).

\bibitem{vdW2025III} M.~van~der~Westhuizen, A.~Abebe and E.~Di~Valentino, Phys.\ Dark Univ.\ \textbf{50}, 102121 (2025).

\bibitem{Giare2024} W.~Giar\`e, M.~A.~Sabogal, R.~C.~Nunes and E.~Di~Valentino, Phys.\ Rev.\ Lett.\ \textbf{133}, 251003 (2024).

\bibitem{Silva2025} E.~Silva, M.~A.~Sabogal, M.~Scherer, R.~C.~Nunes, E.~Di~Valentino and S.~Kumar, Phys.\ Rev.\ D \textbf{111}, 123511 (2025).

\bibitem{PanSaridakis2026} S.~Pan, S.~Paul, E.~N.~Saridakis and W.~Yang, Phys.\ Rev.\ D \textbf{113}, 023515 (2026).

\bibitem{Figueruelo2026} D.~Figueruelo, M.~van~der~Westhuizen, A.~Abebe and E.~Di~Valentino, Phys.\ Dark Univ.\ \textbf{52}, 102238 (2026).

\bibitem{Guedezounme2026} S.~L.~Guedezounme, B.~R.~Dinda and R.~Maartens, JCAP \textbf{01}, 062 (2026).

\bibitem{LiZhang2025} Y.-H.~Li and X.~Zhang, JCAP \textbf{12}, 018 (2025).

\bibitem{Yang2026beyond} W.~Yang, S.~Zhang, S.~Pan, A.~Paliathanasis and E.~N.~Saridakis, arXiv:2608.21938 [astro-ph.CO].

\bibitem{DiValentinoMena2020} E.~Di~Valentino and O.~Mena, Mon.\ Not.\ Roy.\ Astron.\ Soc.\ \textbf{500}, L22 (2020).

\bibitem{chap}  G.~Aguilar-Pérez, M.~Cruz, M.~Fathi and J.~R.~Villanueva, Eur. Phys. J. C \textbf{86}, 573 (2026).

\bibitem{Pan2019sign} S.~Pan, W.~Yang, C.~Singha and E.~N.~Saridakis, Phys.\ Rev.\ D \textbf{100}, 083539 (2019).

\bibitem{Escamilla2023} L.~A.~Escamilla, \"O.~Akarsu, E.~Di Valentino and J.~A.~V\'azquez,
JCAP \textbf{11}, 051 (2023).

\bibitem{Seikel2012} M.~Seikel, C.~Clarkson and M.~Smith,
JCAP \textbf{06}, 036 (2012).

\bibitem{Bonilla2021} A.~Bonilla, S.~Kumar and R.~C.~Nunes,
Eur.\ Phys.\ J.\ C \textbf{81}, 127 (2021).

\bibitem{Cai2010} R.~G.~Cai and Q.~Su,
Phys.\ Rev.\ D \textbf{81}, 103514 (2010).

\bibitem{Salvatelli2014} V.~Salvatelli, N.~Said, M.~Bruni, A.~Melchiorri and D.~Wands,
Phys.\ Rev.\ Lett.\ \textbf{113}, 181301 (2014).

\bibitem{SenPavon2008} A.~A.~Sen and D.~Pav\'on, Phys.\ Lett.\ B \textbf{664}, 7 (2008).

\bibitem{Solano2012} F.~A.~Solano and U.~Nucamendi, JCAP {\bf 04}, 011 (2012).

\bibitem{YangGuoCai2015} T.~Yang, Z.-K.~Guo and R.-G.~Cai, Phys.\ Rev.\ D \textbf{91}, 123533 (2015).

\bibitem{Wang2015} Y.~Wang, G.-B.~Zhao, D.~Wands, L.~Pogosian and R.~G.~Crittenden, Phys.\ Rev.\ D \textbf{92}, 103005 (2015).

\bibitem{CaiTamaniniYang2017} R.-G.~Cai, N.~Tamanini and T.~Yang, JCAP \textbf{05}, 031 (2017).

\bibitem{Yang2019rec} W.~Yang, N.~Banerjee, A.~Paliathanasis and S.~Pan, Phys.\ Dark Univ.\ \textbf{26}, 100383 (2019).

\bibitem{Mukherjee2021} P.~Mukherjee and N.~Banerjee, Phys.\ Rev.\ D \textbf{103}, 123530 (2021).

\bibitem{vonMarttens2021} R.~von~Marttens, J.~E.~Gonzalez, J.~Alcaniz, V.~Marra and L.~Casarini, Phys.\ Rev.\ D \textbf{104}, 043515 (2021).

\bibitem{Bonilla2022} A.~Bonilla, S.~Kumar, R.~C.~Nunes and S.~Pan, Mon.\ Not.\ Roy.\ Astron.\ Soc.\ \textbf{512}, 4231 (2022).

\bibitem{Suzuki2012} N.~Suzuki \emph{et al.},

%

\bibitem{DESSN} DES Collaboration, T.M.C. Abbott (Cerro-Tololo InterAmerican Obs.)

\bibitem{Scolnic2022} D.~Scolnic \emph{et al.}, Astrophys.\ J.\ \textbf{938}, 113 (2022).

\bibitem{Brout2022} D.~Brout \emph{et al.}, Astrophys.\ J.\ \textbf{938}, 110 (2022).

\bibitem{Rubin2025} D.~Rubin \emph{et al.}, Astrophys.\ J.\ \textbf{986}, 231 (2025).

\bibitem{Popovic2026} B.~Popovic \emph{et al.} [DES Collaboration], Mon.\ Not.\ Roy.\ Astron.\ Soc.\ \textbf{548}, stag632 (2026).

\bibitem{Simon2005} J.~Simon, L.~Verde and R.~Jimenez, Phys.\ Rev.\ D \textbf{71}, 123001 (2005).

\bibitem{Stern2010} D.~Stern, R.~Jimenez, L.~Verde, M.~Kamionkowski and S.~A.~Stanford, JCAP \textbf{02}, 008 (2010).

\bibitem{Moresco2012} M.~Moresco \emph{et al.}, JCAP \textbf{08}, 006 (2012).

\bibitem{Moresco2015} M.~Moresco, Mon.\ Not.\ Roy.\ Astron.\ Soc.\ \textbf{450}, L16 (2015).

\bibitem{Moresco2016} M.~Moresco \emph{et al.}, JCAP \textbf{05}, 014 (2016).

\bibitem{Moresco2020} M.~Moresco, R.~Jimenez, L.~Verde, A.~Cimatti and L.~Pozzetti, Astrophys.\ J.\ \textbf{898}, 82 (2020).

\bibitem{Moresco2022} M.~Moresco \emph{et al.}, Living Rev.\ Rel.\ \textbf{25}, 6 (2022).

\bibitem{Rasmussen2006} C.~E.~Rasmussen and C.~K.~I.~Williams,
\emph{Gaussian Processes for Machine Learning} (MIT Press, Cambridge, 2006).

\bibitem{Cardenas2019} V.~H.~C\'ardenas, D.~Grand\'on and S.~Lepe,
Eur.\ Phys.\ J.\ C \textbf{79}, 357 (2019).

\bibitem{Lepe2016} S.~Lepe and F.~Pe\~na,
Eur.\ Phys.\ J.\ C \textbf{76}, 507 (2016)

\bibitem{Luongo2014} O.~Luongo and H.~Quevedo,
Gen.\ Rel.\ Grav.\ \textbf{46}, 1649 (2014).

\bibitem{Bonvin2006} C.~Bonvin, R.~Durrer and M.~Kunz,
Phys.\ Rev.\ Lett.\ \textbf{96}, 191302 (2006).

\bibitem{Kunz2009} M.~Kunz,
Phys.\ Rev.\ D \textbf{80}, 123001 (2009).

\bibitem{vonMarttens2019} R.~von Marttens, L.~Casarini, D.~F.~Mota and W.~Zimdahl,
Phys.\ Dark Univ.\ \textbf{23}, 100248 (2019).

\bibitem{Visser2004} M.~Visser,
Class.\ Quant.\ Grav.\ \textbf{21}, 2603 (2004).

\bibitem{PavonWang2009} D.~Pav\'on and B.~Wang,
Gen.\ Rel.\ Grav.\ \textbf{41}, 1 (2009).

\bibitem{WangPavon2008} B.~Wang, C.-Y.~Lin, D.~Pav\'on and E.~Abdalla, Phys.\ Lett.\ B \textbf{662}, 1 (2008).

\bibitem{Jamil2010} M.~Jamil, E.~N.~Saridakis and M.~R.~Setare, Phys.\ Rev.\ D \textbf{81}, 023007 (2010).

\bibitem{Juarez2025} J.~Juarez-Jimenez, A.~Avilez-López, M.~Cruz, Eur. Phys. J. C {\bf 85}, 734 (2025).

\bibitem{callen}
H.~Callen, \emph{Thermodynamics \& an Introduction to Thermostatistics}, Wiley, (2006).

\bibitem{GibbonsHawking1977} G.~W.~Gibbons and S.~W.~Hawking, Phys.\ Rev.\ D \textbf{15}, 2738 (1977).

\bibitem{CaiKim2005} R.-G.~Cai and S.~P.~Kim, JHEP \textbf{02}, 050 (2005).

\bibitem{Luongo2017} O.~Luongo, Entropy \textbf{19}, 551 (2017).

\bibitem{Cobaya} J.~Torrado and A.~Lewis, JCAP \textbf{05}, 057 (2021).

\bibitem{Benisty2024} D.~Benisty, S.~Pan, D.~Staicova, E.~Di~Valentino and R.~C.~Nunes, Astron.\ Astrophys.\ \textbf{688}, A156 (2024).

\bibitem{Planck2018} N.~Aghanim \emph{et al.} [Planck Collaboration], Astron.\ Astrophys.\ \textbf{641}, A6 (2020).

\bibitem{Nunes2016} R.~C.~Nunes, S.~Pan and E.~N.~Saridakis, Phys.\ Rev.\ D \textbf{94}, 023508 (2016).

\bibitem{Shafieloo2012} A.~Shafieloo, A.~G.~Kim and E.~V.~Linder, Phys.\ Rev.\ D \textbf{85}, 123530 (2012).

\bibitem{SeikelClarkson2013} M.~Seikel and C.~Clarkson, arXiv:1311.6678 [astro-ph.CO].

\bibitem{CAMB} A.~Lewis, A.~Challinor and A.~Lasenby, Astrophys.\ J.\ \textbf{538}, 473 (2000).

%

\bibitem{curv} C.~Clarkson, M.~Cortes and B.A.Bassett,
JCAP \textbf{08}, 011 (2007).


%

\end{thebibliography}
\end{document}